# Strong configurational dependence of the Stoner temperature in 3d metals

Shiya Chen[1], Yang Sun[1*], and Vladimir Antropov[2, 3†]

[1] Department of Physics, Xiamen University, Xiamen 361005, China

[2] Department of Physics and Astronomy, Iowa State University, Ames, IA 50011, USA

[3] Ames National Laboratory, Ames, Iowa 50011, USA

## Abstract

The Stoner temperature of a metallic magnet is usually calculated for the ferromagnetic configuration. We investigate its dependence on magnetic configuration and electronic structure in Fe, Co, and Ni. At fixed moment directions and equal moment magnitudes, the linear Stoner criterion is determined by the inverse susceptibility of the nonmagnetic state and the Fourier spectrum of the moment directions. We calculate Stoner temperatures of planar and conical spin spirals using local-density approximation (LDA) tight-binding Hamiltonians, with three-body scattering corrections for Co and Ni. Self-consistent calculations in LDA and the generalized-gradient approximation (GGA) for bcc Fe, fcc and hcp Co, and fcc Ni give much larger differences between the two approximations at selected finite wavevectors than in the ferromagnet. In Co, GGA gives finite moments in configurations that are nearly nonmagnetic in LDA; at several wavevectors the converged GGA moment depends on the initial polarization. In ferromagnetic Ni, reducing the exchange field to bring the splitting at $L$ close to experiment lowers the electronic collapse temperature from about 2500 to 880 K in LDA and from 3000 to 1100 K in GGA. In both approximations the moment can disappear at much lower temperatures in spin spirals. A large ferromagnetic Stoner temperature therefore does not establish the stability of moment formation at finite wavevectors. Calculations at selected wavevectors with the original and reduced exchange-correlation fields provide a test of moment stability for high-throughput searches of magnetic materials.

## I. Introduction

In a Stoner calculation the magnetic moment decreases as thermal excitations change the occupations of the spin-split bands. The Stoner temperature $T_S$ is usually determined for the spatially uniform ferromagnetic configuration. In a noncollinear configuration the electronic spectrum also depends on the relative directions of the moments, and the electronic temperature at which the moment disappears can be different.

Gunnarsson’s calculations [1] in 1976 provided an argument for a Heisenberg description of ferromagnetic transition metals. Using a Stoner-like model derived within the local spin-density approximation, he obtained Curie temperatures of 4400–6200 K for Fe, 3300–4800 K for Co, and 2900 K for Ni, considerably higher than the experimental values of 1040, 1400, and 631 K, respectively. These calculated temperatures, which we refer to as Stoner temperatures, characterize the electronic collapse of the uniform magnetic polarization at fixed ferromagnetic order. To extend this argument to noncollinear configurations, the large electronic scale must persist as the relative directions of the moments change.

In 1983, Pindor et al. [2] performed self-consistent electronic structure calculations for the disordered local moment (DLM) state of Fe, Co, Ni, and Cr and determined the temperature dependence of the local moments and the corresponding Stoner temperatures. They obtained local moments above the Curie temperature of about 85% of the ground-state value in Fe and about 50% in Co and Ni. No self-consistent moment was found in DLM Cr. The DLM formulation was developed further in Ref. [3].

[*]Email: yangsun@xmu.edu.cn

[†]Email: antropov@ameslab.gov

In 1990, Turzhevskii, Liechtenstein, and Katsnelson [4] studied local spin rotations in ferromagnetic Fe and Ni using the LMTO Green-function impurity method. In Ni the magnitude of the rotated atomic moment decreases rapidly with the rotation angle and vanishes at $90^\circ$, whereas in Fe the moment changes relatively little up to this angle. They also analyzed the dependence of the moment magnitude on its orientation using an Anderson impurity model in a ferromagnetic host.

Sandratskii and Guletskii pioneered the spin-spiral method for calculating the electronic structure of noncollinear magnets [5, 6]. Using this method, they calculated the electronic spectrum, magnetic moment, and total energy of bcc Fe as functions of the angle between neighboring moments [7]. The moment was found to be relatively stable over a broad range of angles, whereas considerable deviations from Heisenberg behavior appeared at large angles. Sandratskii and Kuvaldin [8] calculated constrained moment magnitudes in bcc Fe and fcc Ni. Using longitudinal and transverse constraining fields, they obtained the energy as a function of the moment magnitude and the relative orientations of the moments. They found a decrease of the longitudinal restoring stiffness with increasing angle between neighboring moments, as well as magnetic and nonmagnetic solutions at the same angle in their model. They also considered the statistical integration measures $dm$ and $m^2\,dm$; no such averaging is performed here.

Sandratskii and Kübler [9] calculated the wavevector-dependent static susceptibility and the self-consistent moments of spin spirals in Fe, Co, and Ni. They found a disappearance of the moment at finite wavevectors in fcc and hcp Co and in Ni.

In 1995–1996, *ab initio* spin-dynamics calculations for fcc Fe by Antropov et al. [10, 11] showed that the local moment depends strongly on the wavevector of a spin spiral even at a fixed lattice constant. Noncollinear configurations with inequivalent low- and high-spin Fe sites were also found.

Töws and Pastor [12] calculated the electronic-temperature dependence of spin spirals in transition-metal chains and Ni monolayers and found that the moments in their systems were relatively stable as both wavevector and electronic temperature changed.

We calculate the relaxed moments and Stoner temperatures of planar and conical spin spirals in bcc Fe, Co, and fcc Ni. The tight-binding calculations use hcp Co; the self-consistent calculations include both hcp and fcc Co. We define the Stoner temperature from the quadratic term of the magnetic free energy, with the directions fixed and the moments of equal magnitude: it is the highest temperature at which the nonmagnetic state changes from unstable to stable on heating.

We use spin-dependent LDA tight-binding Hamiltonians [13] and bands renormalized by three-body scattering (3BS) self-energies [14] for Co and Ni. In self-consistent VASP calculations of planar spirals we compare LDA and GGA and vary the exchange-correlation field. The experimental splitting at $L$ in Ni sets the scale of the field reduction in Ni.

The electronic temperature is varied at fixed moment directions. We use the experimental Curie temperature $T_C$ as a reference; statistical averaging over spin fluctuations will be considered separately. We examine whether moment formation remains favorable at finite wavevectors when $T_S^{\mathrm{FM}}$, the ferromagnetic Stoner temperature, is much larger than $T_C$. This question is also relevant to high-throughput searches, where a few spin-spiral calculations with a reduced exchange-correlation field can test the sensitivity of the moments without a many-body self-energy calculation for each material.

# II. Configurational dependence of the Stoner temperature

## A. Stoner criterion at fixed moment directions

We describe the moment directions by the unit vectors $\mathcal{C} = \{\mathrm{e}_i\}$ and initially restrict all the atomic moments to have the same magnitude $m$,

$$\mathrm{m}_i = m\mathrm{e}_i. \tag{1}$$

The electronic free energy per atom at fixed directions is $F(m, \mathcal{C}, T_e)$, where $T_e$ is the electronic temperature. The free energy includes the electronic entropy but not the entropy associated with the distribution of moment directions. We keep the lattice and the total number of electrons fixed and neglect spin-orbit coupling. The moment $m$ is the local spin moment, not the magnetization per atom of the entire magnetic configuration.

To determine the conditions for moment formation, we expand the constrained electronic free energy about the nonmagnetic state. Time-reversal symmetry makes this expansion even in $m$:

$$F - F_{\mathrm{NM}} = \frac{1}{2} a_{\mathcal{C}}(T_e) m^2 + \frac{1}{4} b_{\mathcal{C}}(T_e) m^4 + O(m^6). \tag{2}$$

Here $F_{\mathrm{NM}}$ is independent of $\mathcal{C}$. The coefficients are obtained with the directions fixed and the other electronic degrees of freedom relaxed. We use the mean-field free energy near the nonmagnetic state, including temperatures at which this state is unstable. For $a_{\mathcal{C}} < 0$, forming infinitesimal moments with the directions $\mathcal{C}$ lowers the free energy. For $a_{\mathcal{C}} > 0$, the nonmagnetic state is stable against infinitesimal changes of the common moment magnitude, but not necessarily against other moment variations.

We define the configurational Stoner temperature by

$$a_{\mathcal{C}}(T_S) = 0, \tag{3}$$

with $a_{\mathcal{C}} < 0$ immediately below and $a_{\mathcal{C}} > 0$ immediately above $T_S$. If there is more than one such crossing, $T_S$ denotes the highest one. We retain the lower-temperature stability intervals separately. If the scan contains no such crossing, we report no resolved Stoner temperature in that interval. For uniform ferromagnetic order Eq. (3) is the usual linear Stoner criterion. It gives the temperature of moment disappearance if the magnetic transition is continuous and no other finite-moment minimum intervenes.

The quadratic coefficient can be obtained directly from the static magnetic response of the nonmagnetic electronic system. Let $K_{ij}$ denote its inverse spin susceptibility, in units of energy per squared moment, with the normalization in which a field $\mathrm{h}_i$ couples to the moment as $-\mathrm{h}_i \cdot \mathrm{m}_i$. In the absence of spin-orbit coupling the inverse response is diagonal and identical in the three spin components. The second-order change of the free energy per atom is

$$F^{(2)} = \frac{1}{2N} \sum_{ij} K_{ij}(T_e) \mathrm{m}_i \cdot \mathrm{m}_j, \tag{4}$$

where $N$ is the number of atoms. The inverse response is that of the interacting electronic model after relaxation of the internal exchange field, not the inverse bare electron-hole susceptibility. Substitution of Eq. (1) gives

$$a_{\mathcal{C}}(T_e) = \frac{1}{N} \sum_{ij} K_{ij}(T_e) \mathrm{e}_i \cdot \mathrm{e}_j. \tag{5}$$

Thus the Stoner temperature depends on the spatial correlations between moment directions. A uniform rotation of all moments leaves it unchanged. Two configurations with the same magnetization can have different Stoner temperatures.

For a Bravais lattice, let

$$\mathrm{e}_{\mathrm{q}} = \frac{1}{N} \sum_i \mathrm{e}_i \, e^{-i\mathrm{q} \cdot \mathrm{R}_i}, \qquad w_{\mathcal{C}}(\mathrm{q}) = \left| \mathrm{e}_{\mathrm{q}} \right|^2. \tag{6}$$

The sum of $w_{\mathcal{C}}(\mathrm{q})$ over the Brillouin zone is unity. Translational symmetry of the nonmagnetic state gives

$$a_{\mathcal{C}}(T_e) = \sum_{\mathrm{q}} K(\mathrm{q}, T_e) w_{\mathcal{C}}(\mathrm{q}), \tag{7}$$

where $K(\mathrm{q}, T_e)$ is the Fourier transform of $K_{ij}$. The Stoner criterion for this configuration is

$$\boxed{\sum_{\mathrm{q}} K(\mathrm{q}, T_S) w_{\mathcal{C}}(\mathrm{q}) = 0.} \tag{8}$$

The uniform weight is the squared reduced magnetization. The finite-wavevector weights describe the spatial distribution of the moment directions and contribute separately to $T_S$. If all moment components can vary, a negative eigenvalue of the full inverse susceptibility signals an instability of the nonmagnetic state. Equation (8) tests moment formation at fixed directions and equal magnitudes.

For a crystal with $n_s$ atoms per primitive cell, the inverse susceptibility is a matrix $K_{ab}(\mathrm{q}, T_e)$ in the sublattice indices $a, b$. If $\mathrm{R}_l$ is a lattice vector and $\tau_a$ is the position of atom $a$ within the cell, we define the Fourier amplitudes using the phase $\exp[-i\mathrm{q} \cdot (\mathrm{R}_l + \tau_a)]$ and the normalization $1/N_c$, where $N_c$ is the number of cells. The corresponding generalization of Eq. (7) is

$$a_{\mathcal{C}}(T_e) = \frac{1}{n_s} \sum_{\mathrm{q},ab} K_{ab}(\mathrm{q}, T_e)\, \mathrm{e}_{a\mathrm{q}}^{*} \cdot \mathrm{e}_{b\mathrm{q}}. \tag{9}$$

The matrix $K$ must be defined with the same Fourier phase convention. For the hcp Co spin spirals of Sec. V, the two sublattice moments have equal magnitudes and their relative phase is determined by the atomic positions within the cell. The internal exchange fields are restricted to the corresponding common mode. The scalar inverse response used for Co spirals includes relaxation of the common internal field only; it need not equal the projection of the inverse susceptibility with independently relaxed sublattice fields.

## B. Planar and conical spin spirals

In a spin spiral with wavevector $\mathrm{q}$ and cone angle $\theta$, the moment directions are

$$\mathrm{e}_i = \begin{pmatrix} \sin\theta \cos(\mathrm{q} \cdot \mathrm{R}_i) \\ \sin\theta \sin(\mathrm{q} \cdot \mathrm{R}_i) \\ \cos\theta \end{pmatrix}. \tag{10}$$

Here $\mathrm{R}_i$ is the atomic position, including the basis position for hcp Co. The ferromagnet corresponds to $\theta = 0$ or $\mathrm{q} = 0$ and planar spirals to $\theta = \pi/2$. The uniform component of a conical spiral has magnitude $m\cos\theta$. At fixed $\mathrm{q}$, the angle between two moments separated by $\mathrm{R}$ is determined by

$$\mathrm{e}_i \cdot \mathrm{e}_j = \cos^2\theta + \sin^2\theta \cos(\mathrm{q} \cdot \mathrm{R}). \tag{11}$$

The relative angle between neighboring moments depends on both variables: in a long-wavelength spiral the nearest neighbors can be nearly parallel even at a large cone angle.

The Fourier components of a cone consist of a uniform longitudinal component and two transverse components at $\pm\mathrm{q}$. The uniform weight is $\cos^2\theta$, and the total transverse weight is $\sin^2\theta$. Equation (7) then gives

$$a(\mathrm{q}, \theta, T_e) = K(0, T_e)\cos^2\theta + K(\mathrm{q}, T_e)\sin^2\theta. \tag{12}$$

For hcp Co, the same expression holds when the two coefficients describe the uniform and spiral patterns of the sublattice moments in the common-mode approximation. The Stoner temperature of a cone is obtained from

$$\boxed{K(0, T_S)\cos^2\theta + K(\mathrm{q}, T_S)\sin^2\theta = 0.} \tag{13}$$

At a given wavevector, the quadratic coefficient for any cone angle follows from just the uniform and spiral inverse responses. At finite moment the bands must be calculated for each angle separately.

In the conventional one-band Stoner model, for example, with a local exchange energy $-Im^2/4$ and the spin moment expressed numerically in units of $\mu_B$, the inverse response is $K(\mathrm{q}, T_e) = 1/\chi_0(\mathrm{q}, T_e) - I/2$, where $\chi_0$ is the noninteracting spin response in this normalization. At $\mathrm{q} = 0$ and zero electronic temperature, $\chi_0 = 2N_\sigma(E_F)$ for a spin-degenerate band with density of states $N_\sigma$ per spin. The criterion becomes $IN_\sigma(E_F) = 1$. Equation (13) does not require the interaction to be represented by a single Stoner parameter. In the multiorbital calculations below we obtain $K$ from the physical spin response including the internal exchange-field relaxation.

Let $T_S^{\mathrm{FM}}$ be the Stoner temperature for the ferromagnetic configuration. If $K(0,T)$ has a simple zero there, expansion of Eq. (13) about $\theta = 0$ gives

$$T_S(\mathrm{q},\theta) = T_S^{\mathrm{FM}} - \frac{K(\mathrm{q},T_S^{\mathrm{FM}})}{K'_0(T_S^{\mathrm{FM}})} \sin^2\theta + O(\sin^4\theta), \tag{14}$$

where $K'_0 = \partial K(0,T)/\partial T$. At an upper boundary with a simple zero, $K'_0 > 0$. If $K(\mathrm{q},T_S^{\mathrm{FM}}) > 0$, the Stoner temperature decreases with increasing cone angle. The reduction depends on the finite-wavevector inverse susceptibility and the temperature derivative of the uniform inverse susceptibility. For a negative $K(\mathrm{q},T_S^{\mathrm{FM}})$, the initial change has the opposite sign; additional roots can change which crossing defines $T_S$.

At fixed electronic temperature, when $K(0,T_e) < 0$ and $K(\mathrm{q},T_e) > 0$, the boundary of moment formation from the nonmagnetic state is given by

$$\tan^2\theta_c(\mathrm{q},T_e) = -\frac{K(0,T_e)}{K(\mathrm{q},T_e)}. \tag{15}$$

The nonmagnetic state is linearly unstable against moment formation in cones with $0 \leq \theta < \theta_c$ and linearly stable for $\theta > \theta_c$, up to $\pi/2$. If both inverse responses are negative, all cone angles are unstable; if both are positive, none is unstable. If $K(0,T_e) > 0$ but $K(\mathrm{q},T_e) < 0$, the instability instead occurs at large cone angles. In all cases the criterion concerns infinitesimal moment formation. Equations (13) and (15) describe the same linear-instability boundary, with temperature or angle as the independent variable.

## C. Moment magnitude and the order of moment collapse

The Stoner temperature does not by itself determine the magnitude of the moment at low electronic temperatures. The moment is obtained by minimizing the magnetic free energy with respect to $m$ at fixed $\mathcal{C}$ and $T_e$. For a continuous transition with $b_{\mathcal{C}}(T_S) > 0$, Eq. (2) gives, to leading order on the magnetic side,

$$m^2 = -\frac{a_{\mathcal{C}}}{b_{\mathcal{C}}}, \qquad F_{\mathrm{mag}} - F_{\mathrm{NM}} = -\frac{a_{\mathcal{C}}^2}{4b_{\mathcal{C}}}. \tag{16}$$

The longitudinal restoring stiffness at the magnetic minimum is

$$K_{LL} = \left.\frac{\partial^2 F}{\partial m^2}\right|_{m=m_{\mathrm{eq}}} = -2a_{\mathcal{C}} + O(m_{\mathrm{eq}}^4). \tag{17}$$

The stiffness tends to zero at the continuous collapse of the moment. Both $a_{\mathcal{C}}$ and $b_{\mathcal{C}}$ may depend on the magnetic configuration. Thus two configurations with similar low-temperature moments may have different Stoner temperatures and longitudinal stiffnesses. The full nonlinear energy is needed when the moment is not small.

A negative fourth-order coefficient permits discontinuous moment collapse. Retaining terms through sixth order, with a stabilizing term $c_{\mathcal{C}}m^6/6$, $c_{\mathcal{C}} > 0$, the magnetic and nonmagnetic free energies are equal at

$$a_{\mathcal{C}} = \frac{3b_{\mathcal{C}}^2}{16c_{\mathcal{C}}}, \qquad m^2 = -\frac{3b_{\mathcal{C}}}{4c_{\mathcal{C}}}. \tag{18}$$

At the free-energy crossing, both states are locally stable. Within the sixth-order expansion, the finite-moment minimum remains metastable up to $a_{\mathcal{C}} = b_{\mathcal{C}}^2/(4c_{\mathcal{C}})$. Neither boundary is given by Eq. (3), which locates the nonmagnetic spinodal. A positive fourth-order coefficient gives a continuous magnetic branch near $m = 0$ but does not rule out a separate minimum at finite moment. The linear Stoner temperature can thus differ from both the temperature at which the free energies are equal and the temperature at which the metastable magnetic solution disappears. Locating the latter two temperatures requires the nonlinear free energy.

The temperatures obtained from Eqs. (3) and (13) refer to fixed moment directions and are not equilibrium Curie temperatures.

# III. Electronic structure and computational method

## A. Spin-dependent tight-binding Hamiltonians

We use the spin-dependent LDA tight-binding Hamiltonians of Ref. [13], based on the Naval Research Laboratory parametrization. The magnetic extensions of this method are described in Ref. [15]. In Secs. III–V, LDA denotes these tight-binding bands. The lattice constants are fixed. The basis consists of one $s$, three $p$, and five $d$ orbitals per atom. The lattice constants, number of valence electrons, and range of the hopping and overlap integrals are given in Table I. In Fe and Ni the matrices for the first and second neighbors are reconstructed from the three-center integrals using cubic symmetry. For hcp Co we use two-center Slater–Koster integrals, including the on-site $p$–$d$ mixing allowed by the site symmetry. The first set of Co integrals describes the basal and adjacent-plane nearest neighbors, the second describes the more distant neighbors in the adjacent planes, and the third describes neighbors along the hexagonal axis. The two atoms in the primitive cell have positions $\tau_1 = 0$ and $\tau_2 = \left(0, -a/\sqrt{3}, c/2\right)$ in our choice of basal axes.

Table I. Parameters of the original spin-dependent tight-binding Hamiltonians of Ref. [13]. $n_s$ is the number of atoms in the primitive cell and $n_e$ the number of valence electrons per atom. The lattice constants are in Å. The Co integrals are grouped into three sets as described in the text.

| | **Fe** | **Co** | **Ni** |
| --- | --- | --- | --- |
| Structure | bcc | hcp | fcc |
| $a$ | 2.8606 | 2.5071 | 3.5235 |
| $c$ | – | 4.0686 | – |
| $n_s$ | 1 | 2 | 1 |
| $n_e$ | 8 | 9 | 10 |
| Orbitals per spin per cell | 9 | 18 | 9 |
| Center integrals | Three | Two | Three |
| Neighbor sets | 2 | 3 | 2 |
| Tables in Ref. [13] | 4.42, 4.47 | 4.57, 4.63 | 4.69, 4.74 |

In a cell-periodic Bloch convention the spin-resolved Hamiltonian and overlap matrices are

$$
\begin{aligned}
H^{\sigma}(\mathrm{k}) &= \sum_{\mathrm{R}} H^{\sigma}(\mathrm{R}) e^{i\mathrm{k}\cdot\mathrm{R}}, \\
S^{\sigma}(\mathrm{k}) &= \sum_{\mathrm{R}} S^{\sigma}(\mathrm{R}) e^{i\mathrm{k}\cdot\mathrm{R}},
\end{aligned}
\tag{19}
$$

where each matrix includes all orbitals and sites of the primitive cell. The on-site matrices are included in the $\mathrm{R} = 0$ term. We transform the generalized eigenvalue problem $H^{\sigma}u = \epsilon^{\sigma}S^{\sigma}u$ to an orthonormal basis by symmetric Löwdin orthogonalization,

$$
\widetilde{H}^{\sigma} = (S^{\sigma})^{-1/2} H^{\sigma} (S^{\sigma})^{-1/2}. \tag{20}
$$

This transformation preserves the band energies of each spin channel. To construct the noncollinear Hamiltonian we identify the orbital labels of the two separately orthogonalized spin bases. This is a model assumption: the spin-resolved band fits alone do not specify the physical matrix elements between states of opposite spin.

## B. Electron correlations in Co and Ni

The measured exchange splittings and occupied $d$-band dispersions, particularly in Ni, differ from the conventional spin-density-functional bands [16, 17]. We therefore also use correlation-renormalized bands for Co and Ni. Fe is treated with the original LDA bands only. The corrections are based on the three-body scattering (3BS) approximation [18, 14]. In this approximation an electron-removal state is coupled to configurations containing two holes and one electron; the corresponding electron-addition configurations contain two electrons and one hole.

Scattering in the intermediate states includes the interaction of the two like particles and the electron–hole interaction. In a projection of the many-body resolvent onto the one-particle sector, the self-energy has the form

$$\Sigma^{\pm}(z) = V_{\pm}^{\dagger}\left(z - H_{3,\pm}\right)^{-1} V_{\pm}, \tag{21}$$

where $H_{3,\pm}$ includes the kinetic energies and interactions in the corresponding three-particle sector, and $V_{\pm}$ couples it to the one-particle states. In the 3BS method the intermediate-state scattering can be calculated by the Faddeev decomposition [18]. Our reference states are the LDA bands; the self-energy is approximated by local, orbital-dependent $d$-electron terms. We construct static band Hamiltonians from the resulting self-energy, using a band fit for Ni and a linearized Dyson equation for Co.

*Ni.* We use the local Manghi-type correction to the LDA bands with $U = 2$ eV. The orbital-resolved density of states of the ferromagnetic reference was calculated on a $48^3$ mesh with an energy interval of 0.05 eV. The self-energy broadening was 0.12 eV. The self-energies for the cubic $t_{2g}$ and $e_g$ orbitals were calculated for both spin-removal channels. The main quasiparticle energies were obtained by solving the real Dyson equation in a diagonal band approximation,

$$E_{n\mathrm{k}\sigma} = \epsilon_{n\mathrm{k}\sigma} + \sum_{\alpha \in d} |v_{\alpha n\mathrm{k}\sigma}|^2 \,\mathrm{Re}\Sigma_{\alpha\sigma}(E_{n\mathrm{k}\sigma}), \tag{22}$$

where $v$ denotes the reference orbital eigenvectors in the orthonormal representation. The reference energy for the self-energy calculation is 0.641 Ry. The removal self-energy was extended above the Fermi energy for constructing the static bands; this extension is not a calculation of the independent addition spectrum.

We fit the corrected energies using first- and second-neighbor hopping integrals with cubic symmetry on a $10^3$ mesh and additional symmetry-line points, with larger weights near the Fermi energy. To retain the orbital character of the reference bands, the fit includes a penalty for changes in the Hamiltonian matrix elements. The original spin-dependent overlap integrals are retained, and the fitted matrices are orthogonalized as in Eq. (20). Both spin-removal corrections are used in the present work. We apply the 3BS approximation to LDA tight-binding bands, rather than using the electronic structure of Ref. [14]. The nine static bands per spin omit the satellite and incoherent spectral weight. Their spin occupations therefore need not give the moment obtained from the full interacting Green function.

Table II. Local real self-energy (eV) and quasiparticle factors used for Co with $U = 1.5$ eV. The entries are evaluated at $\mu_*$. The spin labels refer to the collinear reference state.

| **Orbitals** | $\Sigma_{\uparrow}$ | $\Sigma_{\downarrow}$ | $Z_{\uparrow}$ | $Z_{\downarrow}$ |
| --- | --- | --- | --- | --- |
| $xy, x^2 - y^2$ | 0.4452 | 0.0020 | 0.8785 | 0.9705 |
| $xz, yz$ | 0.4595 | 0.0000 | 0.8817 | 0.9687 |
| $3z^2 - r^2$ | 0.4359 | 0.0026 | 0.8806 | 0.9726 |

*Co.* For hcp Co we use a local opposite-spin interaction with $U = 1.5$ eV and a three-body correction including addition and removal channels. The three groups of $d$ orbitals are $(d_{xy}, d_{x^2-y^2})$, $(d_{xz}, d_{yz})$, and $d_{3z^2-r^2}$. We retain the constant and linear terms of the real self-energy near the reference chemical potential $\mu_*$,

$$\mathrm{Re}\Sigma^{\sigma}(E) \simeq \mathrm{Re}\Sigma^{\sigma}(\mu_*) + (1 - Z_{\sigma}^{-1})(E - \mu_*), \tag{23}$$

$$Z_{\alpha\sigma} = [1 - \partial_E \mathrm{Re}\Sigma_{\alpha\sigma}(\mu_*)]^{-1}. \tag{24}$$

Only the real part is used in this expansion. The static Hamiltonian obtained from the linearized Dyson equation is

$$H_{\mathrm{qp}}^{\sigma}(\mathrm{k}) = \mu_* 1 + Z_{\sigma}^{1/2}\left[\widetilde{H}^{\sigma}(\mathrm{k}) + \mathrm{Re}\Sigma^{\sigma}(\mu_*) - \mu_* 1\right] Z_{\sigma}^{1/2}. \tag{25}$$

The diagonal matrices $\Sigma^{\sigma}$ and $Z_{\sigma}$ are identical on the two Co sites. For the $sp$ orbitals we set the self-energy to zero and $Z$ to unity. The parameters used in Eq. (25) are given in Table II. Here $\mu_* = 0.08016$ eV relative to the original reference energy 0.6938727 Ry. The chemical potential is recalculated when the static Hamiltonian is used at fixed electron number; it need not coincide with $\mu_*$. The real self-energy and its slope are taken from a calculation with 0.03-eV broadening. The original self-energy integration mesh and quadrature settings are unavailable. The parameters in Table II specify the static Hamiltonian. The self-energy shifts and renormalizes the majority $d$ bands much more strongly than the minority bands. This asymmetry is consistent with the spin dependence of the many-body corrections found in the spectral calculations and photoemission measurements of Ref. [19]. The linearized Hamiltonian, however, cannot describe the strong damping and incoherent majority-spin spectral weight reported there.

For both Co and Ni we keep the 3BS-derived reference band matrices fixed as the directions, magnitudes, and electronic temperature change. The exchange field in the spiral Hamiltonian varies, but we do not recalculate the self-energy or include its magnetic response vertex. The magnetic energy parameter $Q$ defined below is calibrated separately for each set of bands. The comparison therefore includes changes in both the reference bands and the calibrated magnetic interaction; it is not a finite-temperature self-consistent 3BS calculation.

## C. Band structures and densities of states

Figure 1 shows the spin-resolved reference bands. In Ni the correction reduces the exchange splitting of the upper $d$ doublet at $L$ from 0.78 to 0.35 eV. The observed splitting of the upper $\Lambda_3$ band near $L$ is $0.31 \pm 0.03$ eV [17]. At $X$ the upper $d$ doublet ($X_5$) splitting decreases from 0.79 to 0.37 eV, compared with 0.33 eV from photoemission [20]. The splitting of the $X_2$ state decreases from 0.79 to 0.34 eV but remains larger than the experimental value of 0.17 eV near $X$. The correction is also incomplete at larger binding energies: the lowest $d$-dominated state at $L$ is about 4.45 eV below $E_F$ in the corrected bands, whereas the measured occupied $d$ bandwidth at $L$ is about 3.4 eV. The binding energy of the lowest state with more than 50% $d$ character is only an approximate measure of the measured bandwidth because of the $sp$–$d$ hybridization. Thus the correlated Ni bands improve the splitting near $E_F$ without reproducing all features of the photoemission spectrum.

For Co the splitting of the upper $d$ doublet at $\Gamma$ decreases from 2.00 to 1.45 eV. The measured upper-band splitting is $0.85 \pm 0.2$ eV [21]; the correction reduces the discrepancy, although the splitting remains too large. The majority $d$ states move toward the Fermi energy, whereas the positions of the minority states change little. In Fe the original LDA bands give a splitting of 1.99 eV for the upper $d$ doublet at $P$ and 1.12 eV for the lower triplet. The experimental exchange splitting of about 1.5 eV at $P$ [16] lies between these values. A quantitative comparison requires identifying the symmetry and dispersion of the corresponding experimental bands.

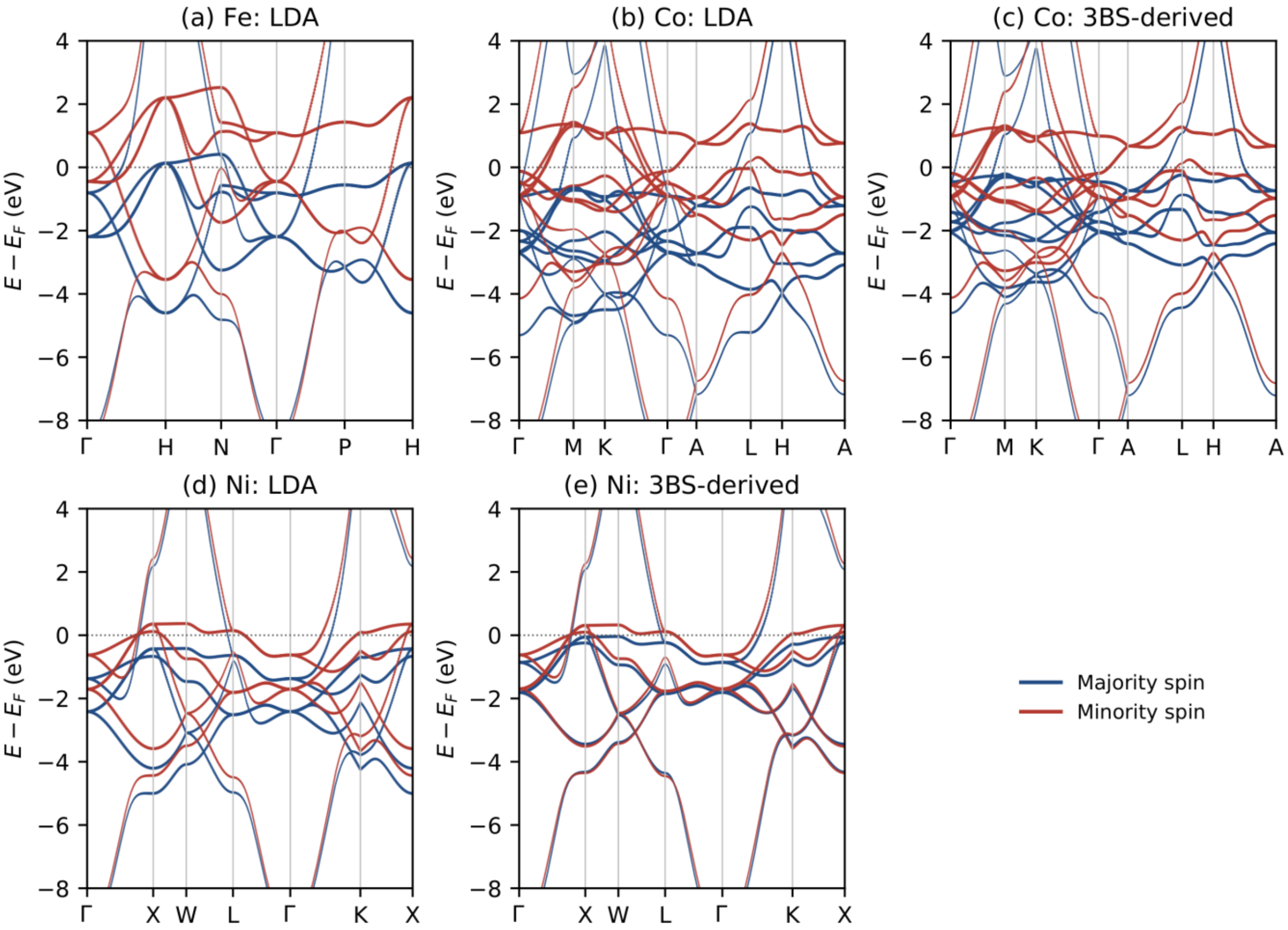

Fig. 1. Spin-resolved ferromagnetic band structures of bcc Fe, hcp Co, and fcc Ni for the five Hamiltonians used in this work. Blue and red denote majority and minority spin, respectively; the thicker points indicate greater $d$ character. Energies are measured relative to the chemical potential of each Hamiltonian at $k_B T_e = 0.015$ eV. The correlated bands are static quasiparticle parameterizations, not interacting spectral functions.

Figure 2 shows the density of states (DOS). The contribution from orbital $\alpha$ is

$$N_\alpha^\sigma(E) = \frac{1}{n_s N_k} \sum_{\mathrm{kn}} \sum_{a=1}^{n_s} \left| v_{a\alpha,n\mathrm{k}}^\sigma \right|^2 \delta(E - \epsilon_{n\mathrm{k}}^\sigma), \tag{26}$$

where $N_k$ is the number of sampled wavevectors. The integral of the total DOS is nine states per spin and atom. The projected occupations are basis dependent and are not charges integrated within atomic spheres. Table III gives the moments, $d$ occupations, and the DOS at the Fermi energy. We characterize the occupied $d$ bandwidth by the interval between the 5th and 95th percentiles of the occupied $d$ weight over the Brillouin zone, thereby reducing the contribution from hybridized bands with small $d$ weight at large binding energies. In both Ni and Co, the corrected bands have a smaller occupied majority $d$-band interval and a larger majority DOS at $E_F$. The change is much smaller for the minority bands. The ferromagnetic moment decreases from 0.67 to $0.56\,\mu_B$ in Ni and from 1.67 to $1.57\,\mu_B$ in Co. These are spin moments; orbital magnetism is not included.

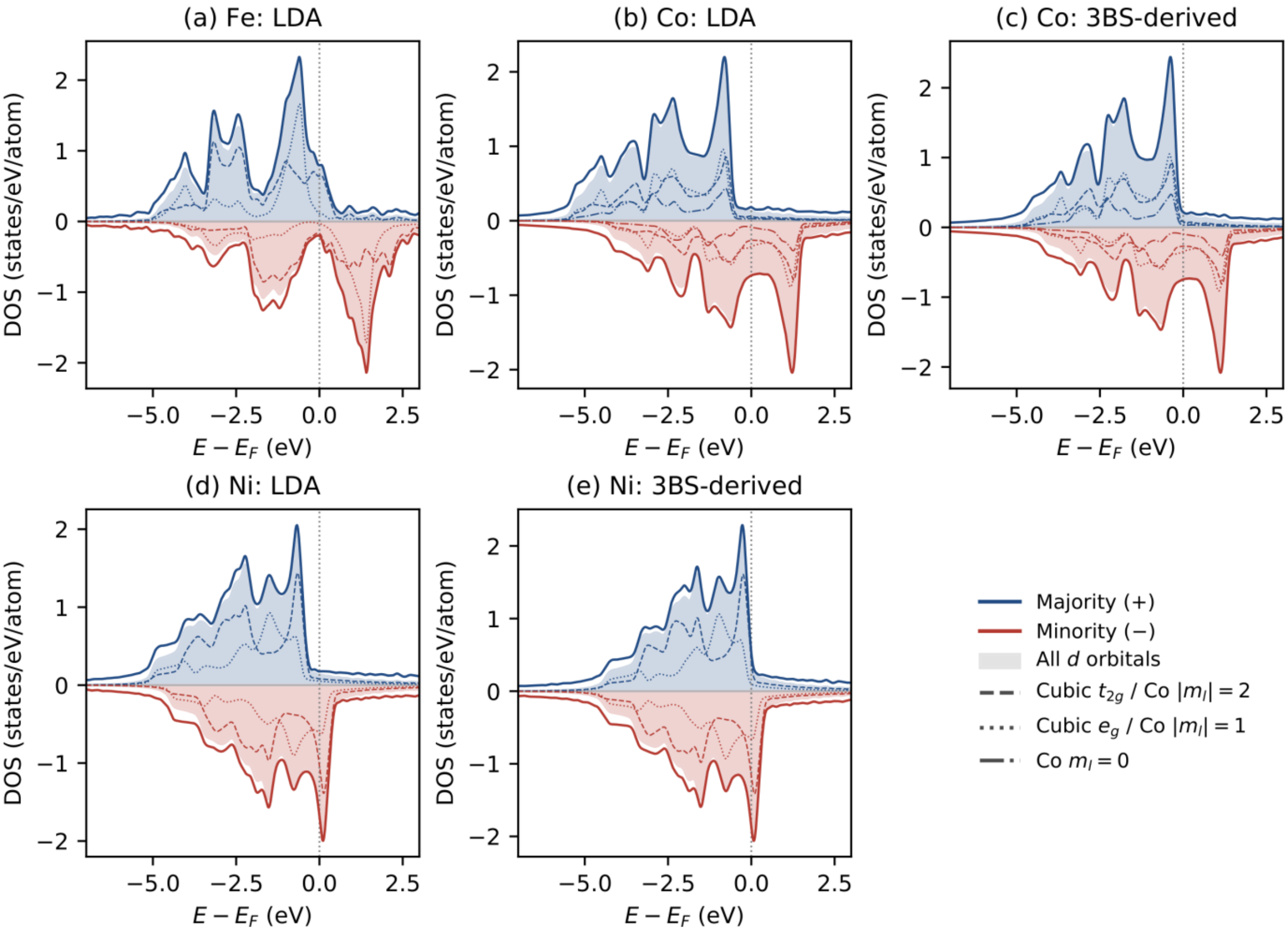

Fig. 2. Spin-resolved densities of states of the ferromagnetic bands in Fig. 1. Minority-spin densities are plotted with a negative sign. Solid lines denote the total DOS per spin and shaded areas the $d$ contribution. The broken lines distinguish $t_{2g}$ and $e_g$ in the cubic metals and the three groups of $d$ orbitals in Co. A $24^3$ shifted mesh and a Gaussian broadening with standard deviation 0.08 eV are used. Orbital weights are defined in the orthonormal tight-binding basis.

Table III. Electronic properties of the five static Hamiltonians on the $24^3$ mesh at $k_B T_e = 0.015$ eV. $m$ is the ferromagnetic spin moment ($\mu_B$/atom); $n_{d\sigma}$ is the occupied $d$ weight per atom; $N_\sigma(E_F)$ is the spin-resolved total DOS of the ferromagnet and $N_0(E_F)$ the total DOS of the spin-degenerate reference, both in states/(eV atom). $W_{d\sigma}$ (eV) denotes the interval containing the middle 90% of occupied $d$ weight. DOS values use a Gaussian standard deviation of 0.08 eV. $Q$ is the magnetic energy parameter defined in Eq. (31).

| **Metal** | **Bands** | $m$ | $n_{d\uparrow}$ | $n_{d\downarrow}$ | $N_\uparrow$ | $N_\downarrow$ | $N_0$ | $W_{d\uparrow}$ | $W_{d\downarrow}$ | $Q$ **(eV)** |
| --- | --- | --- | --- | --- | --- | --- | --- | --- | --- | --- |
| Fe | LDA | 2.10 | 4.36 | 2.13 | 0.80 | 0.20 | 3.77 | 4.02 | 3.31 | 2.178 |
| Co | LDA | 1.67 | 4.64 | 2.94 | 0.18 | 0.73 | 3.08 | 4.12 | 3.61 | 1.720 |
| Co | 3BS-derived | 1.57 | 4.57 | 2.99 | 0.22 | 0.74 | 3.30 | 3.76 | 3.59 | 1.171 |
| Ni | LDA | 0.67 | 4.61 | 3.92 | 0.18 | 1.69 | 3.83 | 3.94 | 3.90 | 0.545 |
| Ni | 3BS-derived | 0.56 | 4.52 | 3.95 | 0.52 | 1.88 | 4.16 | 3.64 | 3.86 | 0.395 |

## D. Noncollinear electronic Hamiltonian and magnetic free energy

Let $H_{\mathrm{ref}}^{\sigma}$ denote the orthonormal reference Hamiltonian, either the original LDA tight-binding Hamiltonian or the static correlation-corrected one. We separate its spin-independent part and exchange-field operator,

$$
\begin{aligned}
H_0(\mathrm{k}) &= \tfrac{1}{2}\left(H_{\mathrm{ref}}^{\uparrow} + H_{\mathrm{ref}}^{\downarrow}\right), \\
B(\mathrm{k}) &= \tfrac{1}{2}\left(H_{\mathrm{ref}}^{\downarrow} - H_{\mathrm{ref}}^{\uparrow}\right).
\end{aligned}
\tag{27}
$$

The spin-degenerate $H_0$ is the nonmagnetic reference of our effective model, not a separate self-consistent nonmagnetic DFT calculation. Its DOS is shown in Fig. 3. The exchange-field operator of the LDA tight-binding Hamiltonian is nonlocal and orbital dependent. Rotating a scalar on-site Stoner field would omit these intersite and orbital-dependent matrix elements. We introduce a dimensionless vector $\mathrm{x}_i$ for the internal exchange field at each site, with the magnitude normalized to unity in the reference ferromagnet. With $\sigma$ the vector of Pauli matrices, the noncollinear Hamiltonian is defined by

$$H[\mathrm{x}] = H_0 \otimes 1 - \frac{1}{2}\{B, \mathrm{x} \cdot \sigma\}. \tag{28}$$

Here $\mathrm{x}$ is diagonal in site and orbital indices. The anticommutator makes the exchange term Hermitian for nonuniform $\mathrm{x}_i$. We use this exchange operator in all five band models.

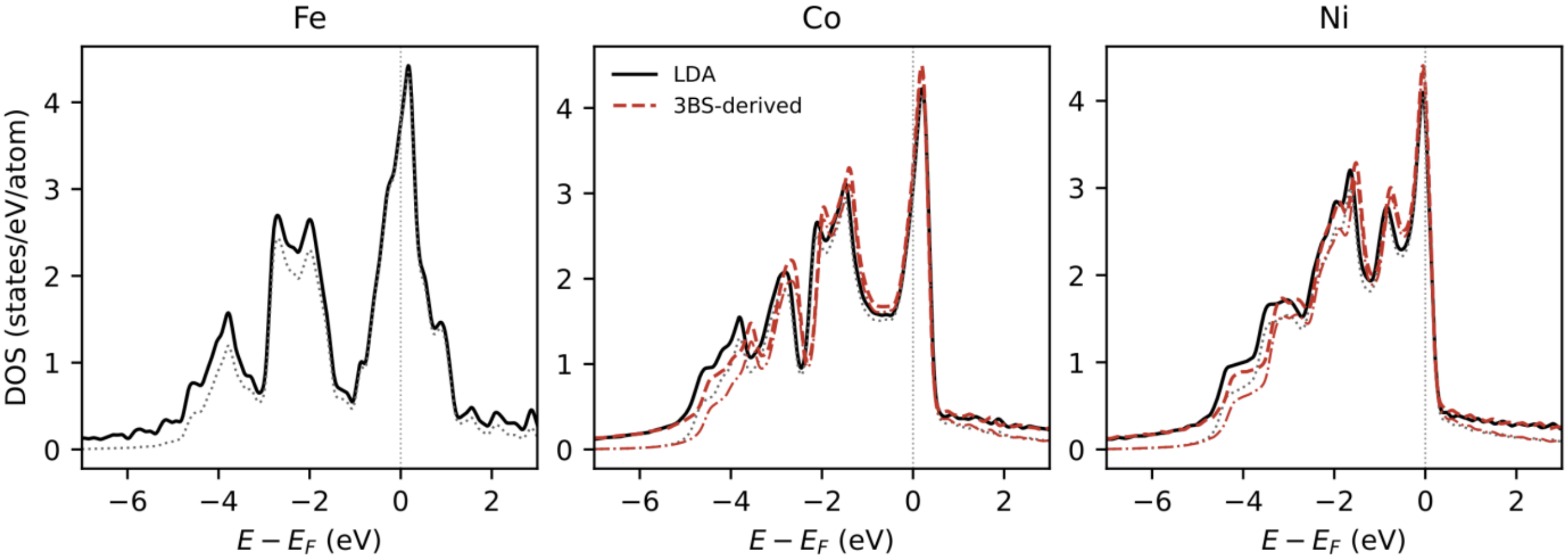

Fig. 3. Densities of states of the spin-degenerate reference Hamiltonians $H_0$ used for the response calculations. Both spin channels are included. Black solid (gray dotted) lines denote total ($d$) DOS of the original LDA reference; red dashed (dash-dotted) lines denote the corresponding quantities derived from the corrected bands. The electron number is fixed separately in each model. The finite-temperature response is calculated from the bands and matrix elements, not from these broadened DOS curves.

For a conical exchange-field spiral we take $x_i^z = x_z$ and $x_i^x + i x_i^y = x_\perp \exp[i\mathrm{q} \cdot (\mathrm{R}_l + \tau_a)]$ for site $i = (l, a)$. In the absence of spin-orbit coupling we use generalized translational symmetry [5, 6]. Spin-up states at $\mathrm{k}$ and spin-down states at $\mathrm{k} + \mathrm{q}$ constitute the spinor basis. In the cell-periodic convention define $P(\mathrm{q})_{a\alpha,b\beta} = \delta_{ab}\delta_{\alpha\beta}\exp(-i\mathrm{q} \cdot \tau_a)$, $H_0^q = PH_0(\mathrm{k} + \mathrm{q})P^\dagger$ and $B^q = PB(\mathrm{k} + \mathrm{q})P^\dagger$. Absorbing this phase into the second spin component, Eq. (28) becomes

$$\begin{gathered} H_{\mathrm{k}} = \begin{pmatrix} H_0(\mathrm{k}) - x_z B(\mathrm{k}) & -x_\perp B_{\mathrm{kq}} \\ -x_\perp B_{\mathrm{kq}} & H_0^q + x_z B^q \end{pmatrix}, \\ B_{\mathrm{kq}} = \frac{1}{2}[B(\mathrm{k}) + B^q]. \end{gathered} \tag{29}$$

For a Bravais lattice $P = 1$. In Co the intracell phase is necessary for a spiral with the same magnitude on both sites and a phase determined by the actual position of each atom. This convention also permits spirals with $q$ along the hexagonal axis beyond the first zone: at $q = 2\pi/c$ the planar moments on the two sites are antiparallel. The eigenvalue problem has dimension $2(9n_s)$ at each $\mathrm{k}$, independent of the wavelength of the spiral.

To determine the magnitude of the exchange field we add the energy cost $Q|\mathrm{x}|^2/2$ to the electronic free energy per atom. For a common-amplitude spiral,

$$F(\mathrm{x}, T_e) = -\frac{k_B T_e}{n_s N_k} \sum_{n\mathrm{k}} \ln\left[1 + e^{(\mu - \epsilon_{n\mathrm{k}})/k_B T_e}\right] + \mu n_e + \frac{1}{2} Q(x_z^2 + x_\perp^2), \tag{30}$$

where $\epsilon_{n\mathrm{k}}$ are the spinor eigenvalues and $\mu$ is adjusted at every configuration and temperature to conserve the total number of electrons. The quadratic exchange-field cost in Eq. (30) is independent of magnetic configuration and electronic temperature. This is an assumption of the frozen-band model; we do not use the full tight-binding total-energy functional. We calibrate $Q$ by requiring stationarity at $x_z = 1, x_\perp = 0$ in the ferromagnetic reference at $k_B T_e = 0.015$ eV. This gives

$$Q = \frac{1}{n_s N_k} \sum_{\sigma n \mathrm{k}} s_\sigma f_{n\mathrm{k}\sigma} \langle v_{n\mathrm{k}\sigma} | B(\mathrm{k}) | v_{n\mathrm{k}\sigma} \rangle, \tag{31}$$

with $s_\uparrow = 1$ and $s_\downarrow = -1$. The values in Table III are obtained on the $24^3$ mesh; the calibration is repeated on each mesh. No experimental $T_C$ or Stoner temperature enters the calibration.

For a planar spiral the moment direction is fixed by symmetry and we minimize Eq. (30) over $x_\perp$ with $x_z = 0$. We compare the nonmagnetic solution and the finite-amplitude minima found in an amplitude scan followed by one-dimensional minimization. For conical spirals the moment and the exchange field need not have the same direction. To fix the moment direction at the cone angle $\theta$ of Eq. (10), we couple a transverse constraining field $h_T$ to the spin operator in the rotating frame,

$$H_{\mathrm{k}} \rightarrow H_{\mathrm{k}} - h_T S_T, \qquad S_T = -S_z \sin\theta + S_x \cos\theta, \tag{32}$$

where $S_x, S_z$ are Pauli spin operators times the unit orbital matrix, in units with the spin moment expressed numerically in $\mu_B$. Both components of the exchange field are varied, and $h_T$ is chosen such that $m_T = 0$. The stationarity conditions are

$$Q x_z = \langle B_z \rangle, \quad Q x_\perp = \langle B_x \rangle, \quad \langle S_T \rangle = 0, \tag{33}$$

where $B_z = -\partial H_{\mathrm{k}} / \partial x_z$ and $B_x = -\partial H_{\mathrm{k}} / \partial x_\perp$, and the averages are per atom. The physical moment is $m = \langle S_z \rangle \cos\theta + \langle S_x \rangle \sin\theta$. The constraint sets the moment component transverse to the direction in Eq. (10) to zero, so the Legendre correction $h_T m_T$ to the energy vanishes. We follow the finite-moment solution as the cone angle changes and check the residuals of Eq. (33). Failure to converge is not taken as evidence of moment collapse.

## E. Nonmagnetic response and numerical determination of $T_S$

To obtain the inverse susceptibility in Eq. (13), we calculate the response to a field coupled to the physical spin density, with the internal exchange field allowed to relax. In the spin-degenerate bands of $H_0$, the static bare response at wavevector $\mathrm{q}$ is

$$\chi_{AC}^0(\mathrm{q}, T_e) = \frac{2}{n_s N_k} \sum_{\mathrm{k}nl} \frac{f_{n\mathrm{k}} - f_{l,\mathrm{k+q}}}{\epsilon_{l,\mathrm{k+q}} - \epsilon_{n\mathrm{k}}} \times \mathrm{Re}\left[ A_{nl}(\mathrm{k}, \mathrm{q}) C_{nl}^*(\mathrm{k}, \mathrm{q}) \right], \tag{34}$$

where $A, C$ are the physical spin vertex $S$ or the exchange-field vertex $B$. The factor of two accounts for spin degeneracy. For equal energies the quotient is evaluated as $-\partial f / \partial \epsilon$. The vertices between the original cell-periodic orbital bases at $\mathrm{k}$ and $\mathrm{k} + \mathrm{q}$ are $P$ and $[B(\mathrm{k})P + PB(\mathrm{k} + \mathrm{q})]/2$, respectively. The response of Co in this expression is restricted to the common mode with the intracell spiral phase; the two sublattice exchange-field amplitudes are not varied independently. Spin and charge do not mix to linear order in the nonmagnetic state, and the chemical potential in Eq. (34) is determined at fixed electron number.

In the nonmagnetic state, let $h$ be the external field coupled to $S$ at the same wavevector. To first order, the exchange-field amplitude $x$ and the physical moment $m$ satisfy

$$\begin{aligned} Qx &= \chi_{BB}^0 x + \chi_{BS}^0 h, \\ m &= \chi_{SB}^0 x + \chi_{SS}^0 h. \end{aligned} \tag{35}$$

The enhanced physical spin response is therefore

$$X = \frac{m}{h} = \chi_{SS}^0 + \frac{\left| \chi_{BS}^0 \right|^2}{Q - \chi_{BB}^0}. \tag{36}$$

The three bare susceptibilities have different dimensions since $B$ has units of energy and $S$ is expressed in units of $\mu_B$. In our normalization $\chi_{BB}^0$ and $Q$ have units of eV, $\chi_{SS}^0$ has units of $\mu_B^2$/eV, and $\chi_{BS}^0$ has units of $\mu_B$. To evaluate the inverse response at and near a Stoner instability, we write

$$K = \frac{D}{\chi_{SS}^0 D_x}, \qquad D = Q - \chi_{BB}^0, \qquad D_x = D + \frac{|\chi_{BS}^0|^2}{\chi_{SS}^0}. \tag{37}$$

Here $D_x$ is the internal-field stiffness at fixed physical moment. For a positive bare spin susceptibility, $D_x > 0$ ensures local stability of the internal exchange field at fixed physical moment. Equation (37) then gives the quadratic coefficient with that field relaxed. For a planar mode with nonzero $\chi_{BS}^0$ and stable $D_x$, $K$ vanishes when $Q = \chi_{BB}^0$. For conical spirals the two inverse responses, at 0 and $\mathrm{q}$, enter with the weights in Eq. (13); using the exchange-field instability directly for both components would generally give a different moment configuration.

We sample a uniformly shifted primitive reciprocal mesh. The initial paths are along [100] in Fe and Ni and [0001] in Co. The principal magnetic calculations use $24^3$ points for Fe and Ni and $12^3$ for Co, with checks at $36^3$ for Fe and Ni and $24^3$ for Co. Wavevectors in the response calculations are compatible with the mesh so that the shifted mesh for $\mathrm{k} + \mathrm{q}$ contains the same points. The spin-spiral moments at the low-temperature reference are calculated at $k_B T_e = 0.015$ eV (174 K). At fixed band matrices and $Q$, the temperature dependence of the nonmagnetic response comes from the Fermi occupations and the chemical potential. We use a temperature scan from 25 to 30000 K with refinement of the resolved roots. We report the highest negative-to-positive crossing of the quadratic coefficient, as defined in Eq. (3). A missing crossing refers only to the sampled interval. Additional crossings, in particular near low-temperature instabilities, require separate mesh checks. Fourth-order coefficients are checked by small-amplitude free-energy calculations at selected roots.

## IV. Stoner temperatures of the ferromagnetic configurations

For the ferromagnetic reference, we vary the electronic temperature and relax the common exchange-field amplitude without rotating the moments. The two spin Hamiltonians are $H_0(\mathrm{k}) \mp xB(\mathrm{k})$. At each $T_e$ we minimize the free energy of Eq. (30) with respect to $x \geq 0$, keeping the electron number and $Q$ fixed. The spin moment is obtained from the difference in the spin occupations. The Stoner temperature of this configuration is given by

$$\lambda_B\left(T_S^{\mathrm{FM}}\right) = 1, \qquad \lambda_B(T_e) = \frac{\chi_{BB}^0(0, T_e)}{Q}. \tag{38}$$

The dimensionless $\lambda_B$ is the uniform Stoner product for the orbital- and wavevector-dependent exchange-field operator. The nonmagnetic state is unstable to uniform moment formation when $\lambda_B > 1$ (for a nonzero spin coupling and positive $D_x$). If $B = b_0 1$, with $b_0$ a constant, then $\chi_{BB}^0 = b_0^2 \chi_{SS}^0$ (using spin occupations in units of one Bohr magneton), and Eq. (38) reduces to the usual scalar criterion. In the present model, the exchange-field matrix elements, including interband matrix elements, enter the susceptibility in addition to the density of states.

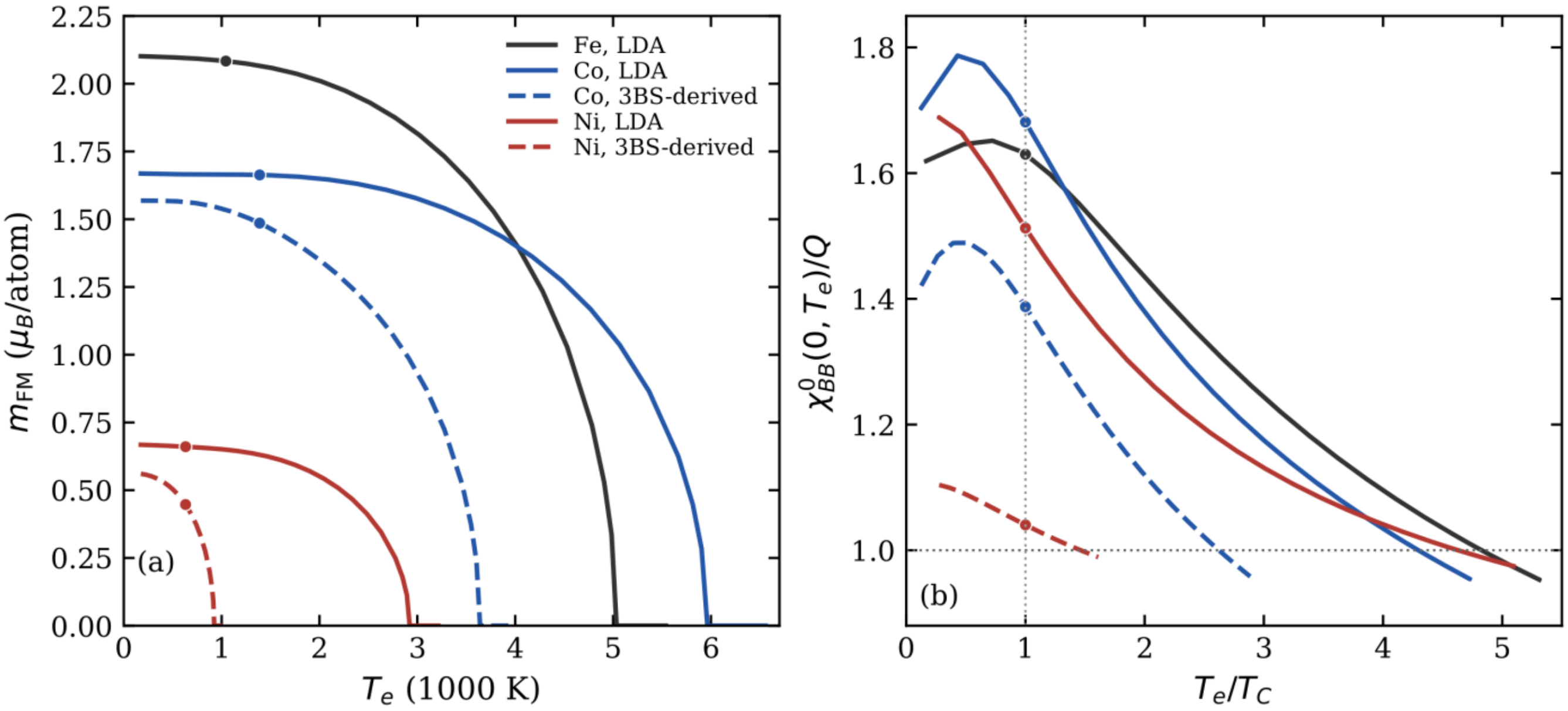

Fig. 4. (a) Magnetic moment of the ferromagnetic configuration as a function of electronic temperature. (b) Nonmagnetic exchange-field susceptibility divided by $Q$, as a function of electronic temperature in units of the experimental Curie temperature. The horizontal dotted line corresponds to the uniform Stoner instability. The circles in both panels denote the electronic temperatures equal to the experimental $T_C$; orientational fluctuations are excluded from these calculations. The meshes are $36^3$ for Fe and Ni and $24^3$ for Co. Solid lines: original LDA bands; dashed lines: 3BS-derived bands. Lines join the calculated points.

Table IV. Ferromagnetic Stoner temperatures compared with Gunnarsson’s calculations (Ref. 1, Table 2). The spin moment $m_r$ and the magnetic free-energy gain $-\Delta F_r = F_{\mathrm{NM}} - F_{\mathrm{FM}}$ are given at $k_B T_e = 15$ meV. The ratio $m_{\mathrm{FM}}(T_C)/m_r$ describes only the effect of electronic temperature at fixed ferromagnetic order. Experimental reference temperatures are 1043, 1388, and 631 K for Fe, Co, and Ni, respectively (Ref. 22). The hcp Co calculations are compared with the Curie temperature of bulk Co, which is fcc at its equilibrium Curie temperature. The calculated $T_S^{\mathrm{FM}}$ values are rounded to the nearest 10 K.

| **Metal** | **Bands** | **Mesh** | $m_r$ **(**$\mu_B$**)** | $m_{\mathrm{FM}}(T_C)/m_r$ | $-\Delta F_r$ **(meV/atom)** | $T_S^{\mathrm{FM}}$ **(K)** | $T_S^{\mathrm{FM}}/T_C$ | **Ref. 1 (K)** |
| --- | --- | --- | --- | --- | --- | --- | --- | --- |
| Fe | LDA | $36^3$ | 2.10 | 0.991 | 293 | 5040 | 4.83 | 4400–6200 |
| Co | LDA | $24^3$ | 1.67 | 0.997 | 271 | 5960 | 4.30 | 3300–4800 |
| Co | 3BS-derived | $24^3$ | 1.57 | 0.947 | 125 | 3640 | 2.62 | — |
| Ni | LDA | $36^3$ | 0.67 | 0.989 | 52.5 | 2920 | 4.63 | 2900 |
| Ni | 3BS-derived | $36^3$ | 0.56 | 0.798 | 9.3 | 920 | 1.46 | — |

The results obtained with the original LDA bands are close to Gunnarsson’s values for Fe and Ni, whereas the Stoner temperature of Co is higher (Table IV). With these bands, $T_S^{\mathrm{FM}}$ exceeds the experimental Curie temperature by more than a factor of four in all three metals. Figure 4(a) shows that at $T_e = T_C$ the uniform moment in these calculations differs from its low-temperature value by about 1% or less. With the moments parallel, electronic excitations therefore have little effect on the moment at $T_C$ in the original LDA tight-binding models.

The additional electronic correlation correction in Co reduces $T_S^{\mathrm{FM}}$ from about 5960 to 3640 K, while the spin moment at the reference temperature decreases from 1.67 to $1.57\mu_B$. The magnetic free-energy gain decreases from 271 to 125 meV/atom. The corrected bands still give a Stoner temperature more than twice the experimental Curie temperature, and the moment at $T_e = T_C$ is only 5% smaller than the reference value. Cobalt transforms from hcp to fcc at approximately 700 K, well below $T_C$ [23]. Our calculations are for fixed hcp Co, so this comparison establishes a temperature scale rather than a prediction for the equilibrium crystal at the Curie temperature.

In Ni the reduction of the Stoner temperature is considerably stronger: from 2920 K with the original LDA bands to about 920 K with the 3BS-derived bands. The reference moment decreases by 16%, but $T_S^{\mathrm{FM}}$ decreases by 68%. The free-energy gain associated with moment formation changes from 52.5 to 9.3 meV/atom. At $T_e = 631$ K the moment obtained with the corrected bands is $0.45\mu_B$, or about 80% of its reference value, even with all moments parallel.

The small Stoner temperature of Ni with the corrected bands follows from the uniform nonmagnetic response [Fig. 4(b)]. At 174 K the ratio $\chi_{BB}^0/Q$ is 1.69 for the original bands and 1.10 for the corrected bands; at $T_e = T_C$ these values are 1.51 and 1.04, respectively. In the corrected model the uniform nonmagnetic instability is weak even at 174 K, and a small further decrease in the susceptibility brings the quadratic coefficient to zero. The nonmagnetic density of states at the Fermi energy actually increases with the correction (Table III). A criterion based on the DOS alone would miss this reduction: the matrix elements of $B$ in $\chi_{BB}^0$ and the separately calibrated $Q$ both change [Eq. (38)].

The calculated uniform moments of all five models approach zero continuously within the sampled temperature and amplitude ranges. To examine the order of collapse, we expand the free energy in $x$:

$$F(x, T_e) - F(0, T_e) = \frac{D(0,T_e)}{2} x^2 + \frac{b_x(T_e)}{4} x^4 + O(x^6). \tag{39}$$

At the Stoner temperature $D = Q - \chi_{BB}^0 = 0$. The fitted coefficients $b_x$ for Fe, Co, and Ni with the original LDA bands are 0.424, 0.291, and 0.053 eV, respectively. With the corrected Co and Ni bands they are 0.227 and 0.018 eV. These are coefficients for the dimensionless internal amplitude, not for the physical moment. Their positive signs imply continuous small-amplitude magnetic branches at the uniform instabilities. At $T_S^{\mathrm{FM}}$ the free energies are higher than that of the nonmagnetic state at every sampled nonzero amplitude between 0.025 and 1.8. The amplitude scans near and above $T_S^{\mathrm{FM}}$ reveal no separate minimum for the uniform moment.

The mesh dependence of $T_S^{\mathrm{FM}}$ is small compared with the changes produced by the correlation corrections. Increasing the meshes from $24^3$ to $36^3$ in Fe and Ni and from $12^3$ to $24^3$ in Co changes the temperatures by less than 2%. In the finite-moment calculations the free energy was sampled at 34 amplitudes between 0 and 1.8 and interpolated as a function of $x^2$, using the exact quadratic coefficient at zero amplitude. A 1 meV energy quadrature of the discrete eigenvalues was used for the thermal sums, with unbinned eigenvalues for the small-amplitude region near the transition. Direct evaluations of the unbinned spectra at selected interpolated minima change the calculated moment by less than $2.1 \times 10^{-5}\mu_B$ and the free energy by less than $5 \times 10^{-4}$ meV/atom.

The decrease of $T_S$ in Stoner calculations can also arise from temperature-dependent changes in the electronic spectra. Jarlborg and Peter [24] found that broadening of the density of states beyond the Fermi occupation broadening was important in estimates of the Stoner temperatures of Fe, Co, and Ni. In the LDA-based tight-binding calculations, including the spin spirals in Sec. V, the reference band matrices and lattice constants are fixed. The exchange-field amplitude is relaxed at each electronic temperature, but electron–phonon broadening and temperature-dependent self-energy corrections are omitted.

# V. Stoner temperatures of noncollinear configurations

For each LDA-based tight-binding reference Hamiltonian and electronic mesh, we vary the moment directions at fixed $Q$. We compare the relaxed moment at the reference electronic temperature $T_r = 174$ K with the Stoner temperature of the same configuration [Eq. (13)].

## A. Planar spin spirals

Figure 5 shows the spin moment and the Stoner temperature of planar spirals along [100] in Fe and Ni and along the $c$ axis in Co. A planar spiral at a wavevector inequivalent to zero on a Bravais lattice has no net magnetization, but can have finite atomic moments. The same holds for the nonuniform planar sublattice patterns of Co considered here. The uniform ferromagnet is recovered at $q = 0$. In hcp Co we extend the axial spiral beyond $A$ to $2A$, at $q = 2\pi/c$. At this wavevector the moments on the two basis atoms are antiparallel, rather than ferromagnetically aligned. The free energy is minimized with respect to the exchange-field amplitude for each planar configuration. We locate the highest negative-to-positive crossing of $D(q, T_e) = Q - \chi^0_{BB}(q, T_e)$, with positive internal-field stiffness at fixed moment.

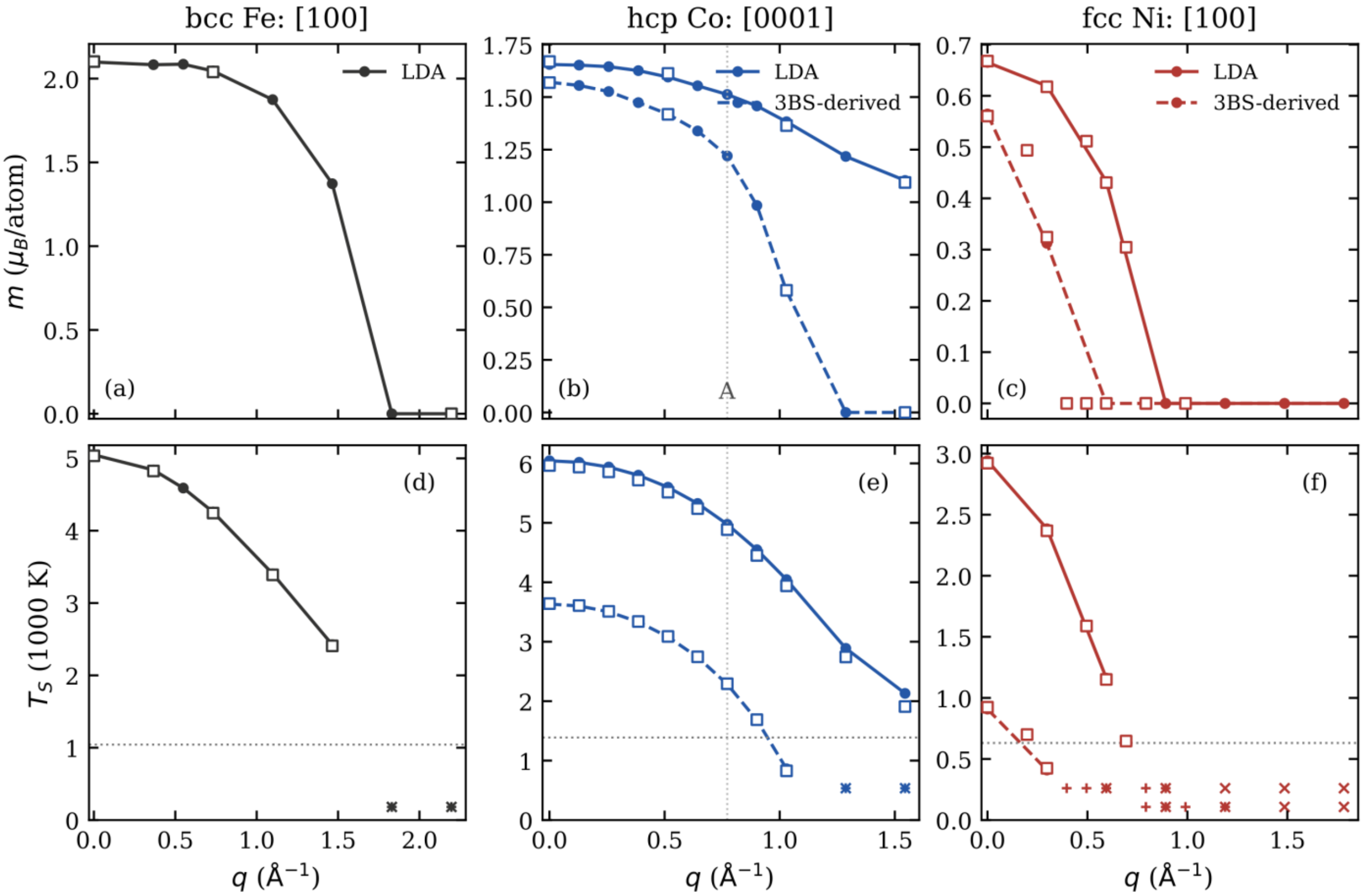

Fig. 5. (a)–(c) Relaxed spin moments at $T_r = 174$ K and (d)–(f) linear Stoner temperatures of planar spin spirals in Fe, Co, and Ni. The wavevector directions are indicated in the upper panels. Filled circles and connecting lines: $24^3$ meshes in Fe and Ni and $12^3$ in Co; open squares: $36^3$ and $24^3$ meshes, respectively. Solid and dashed lines denote the original LDA and 3BS-derived bands. Crosses ($\times$, smaller mesh; $+$, larger mesh) in the strip at the bottom of (d)–(f) denote wavevectors for which no root was found between 25 and 30000 K; their ordinate is not a temperature. The two levels of crosses distinguish the original and corrected band sets. The horizontal dotted lines indicate the experimental $T_C$. The vertical dotted line for Co marks $A$; $2A$ is a two-sublattice antiferromagnetic configuration. Only calculated moment values are shown. Lines join points and do not determine the order of collapse between them.

For Fe the moment remains close to $2.1\mu_B$ at small and intermediate wavevectors. At $q = 0.549$ $Å^{-1}$ it is only 0.6% smaller than in the ferromagnetic state, whereas the Stoner temperature decreases by 9%. At $q = 1.10$ $Å^{-1}$ the moment is $1.87\mu_B$ and $T_S$ is about 3400 K. The LDA tight-binding model gives a rapid reduction of the moment at larger wavevectors and a nonmagnetic state at $H$. Sandratskii and Guletskii [7] obtained a moment of $1.18\mu_B$ for the antiferromagnetic configuration in their self-consistent KKR calculation of bcc Fe, in addition to the relatively stable moment at small angles. The unscaled VASP calculations likewise give finite moments at $H$ in both LDA and GGA (Sec. VI). The absence of a moment at $H$ is a limitation of the tight-binding model.

For Co the original LDA bands give a substantial moment throughout the axial path. At $q = 1.030$ $Å^{-1}$ the moment is $1.36\mu_B$ and the upper Stoner temperature is 3940 K on the $24^3$ mesh. With the correlation correction these values decrease to $0.58\mu_B$ and 830 K, respectively. At $2A$ the original bands still give a moment of $1.09\mu_B$ at 174 K. The nonmagnetic quadratic coefficient there is slightly positive on the $24^3$ mesh; its two temperature zeros occur at about 350 and 1910 K. At 174 K a finite-moment minimum exists even though the nonmagnetic quadratic coefficient is positive. The smaller mesh gives a negative quadratic coefficient at 174 K and only one resolved root. The low-temperature roots are therefore not converged, and they do not establish reentrant thermodynamic magnetism. With the corrected bands the planar free-energy minimum found at $2A$ is nonmagnetic at 174 K; no Stoner root is resolved.

The dependence on wavevector is strongest in Ni. With the original bands, $T_S$ decreases from 2920 K in the ferromagnetic state to 1150 K at $q = 0.594\ \text{Å}^{-1}$, where the moment is $0.43\mu_B$. With the corrected bands, the relaxed planar moment disappears at smaller wavevectors. On the $36^3$ mesh, the corrected bands give $m = 0.32\mu_B$ and $T_S = 420$ K already at $q = 0.297\ \text{Å}^{-1}$. At $q = 0.396\ \text{Å}^{-1}$ the planar solution is nonmagnetic at $T_r$, and no Stoner root was resolved. For the original bands the corresponding low-temperature collapse is bracketed by $q = 0.693$ and $0.793\ \text{Å}^{-1}$. For these sampled wavevectors the difference between the two band sets exceeds the mesh dependence. In the corrected Ni model, $T_S$ falls below $T_C$ already at $q = 0.297\ \text{Å}^{-1}$.

Table V. Directional dependence of the moment and Stoner temperature in selected planar spirals. $q$ is the magnitude of the physical wavevector, and the mesh specifies the electronic integration. For each path, the uniform reference and $Q$ are evaluated on the same mesh. The moments are at $T_r$; temperatures are rounded to 10 K. A dash denotes no resolved root, not $T_S = 0$. These calculations use the restricted common-sublattice mode in Co.

| Metal | Bands | Mesh | Direction and point | $q$ ($\text{Å}^{-1}$) | $m$ ($\mu_B$) | $m/m_{\text{FM}}$ | $T_S$ (K) |
| --- | --- | --- | --- | --- | --- | --- | --- |
| Fe | LDA | $24^3$ | $[110], N$ | 1.553 | 1.57 | 0.75 | 3010 |
| Fe | LDA | $24^3$ | $[100], H$ | 2.196 | 0 | 0 | — |
| Co | LDA | $12^3$ | $\Gamma M, M$ | 1.447 | 1.28 | 0.78 | 3670 |
| Co | 3BS-derived | $12^3$ | $\Gamma M, M$ | 1.447 | 0.14 | 0.09 | 280 |
| Co | LDA | $12^3$ | $\Gamma K, K$ | 1.671 | 1.34 | 0.81 | 4190 |
| Co | 3BS-derived | $12^3$ | $\Gamma K, K$ | 1.671 | 0.63 | 0.40 | 1130 |
| Ni | LDA | $24^3$ | $[111], L/3$ | 0.515 | 0.49 | 0.74 | 1500 |
| Ni | 3BS-derived | $24^3$ | $[111], L/3$ | 0.515 | 0 | 0 | — |

Calculations along other symmetry directions test the dependence on the direction of q (Table V). In Fe the finite moment at $N$ differs from the absence of a moment at $H$. In Co, the basal-plane spirals at $M$ and $K$ also show considerable reductions of the Stoner temperature with the corrected bands. At $K$ the moment remains $0.63\mu_B$ in the corrected model, but the Stoner temperature is below the experimental $T_C$ of bulk Co. For Ni the difference between the two band sets persists along [111].

## B. Conical spin spirals

Changing the cone angle varies the relative moment directions at fixed wavevector of the transverse component. Figure 6 compares the ratios $m(q,\theta)/m_{\text{FM}}$ and $T_S(q,\theta)/T_S^{\text{FM}}$ at wavevectors of approximately 0.5–0.6 $\text{Å}^{-1}$. The normalization uses the ferromagnetic moment and Stoner temperature from the same bands and mesh. We constrain the physical moment angle, not the exchange-field angle.

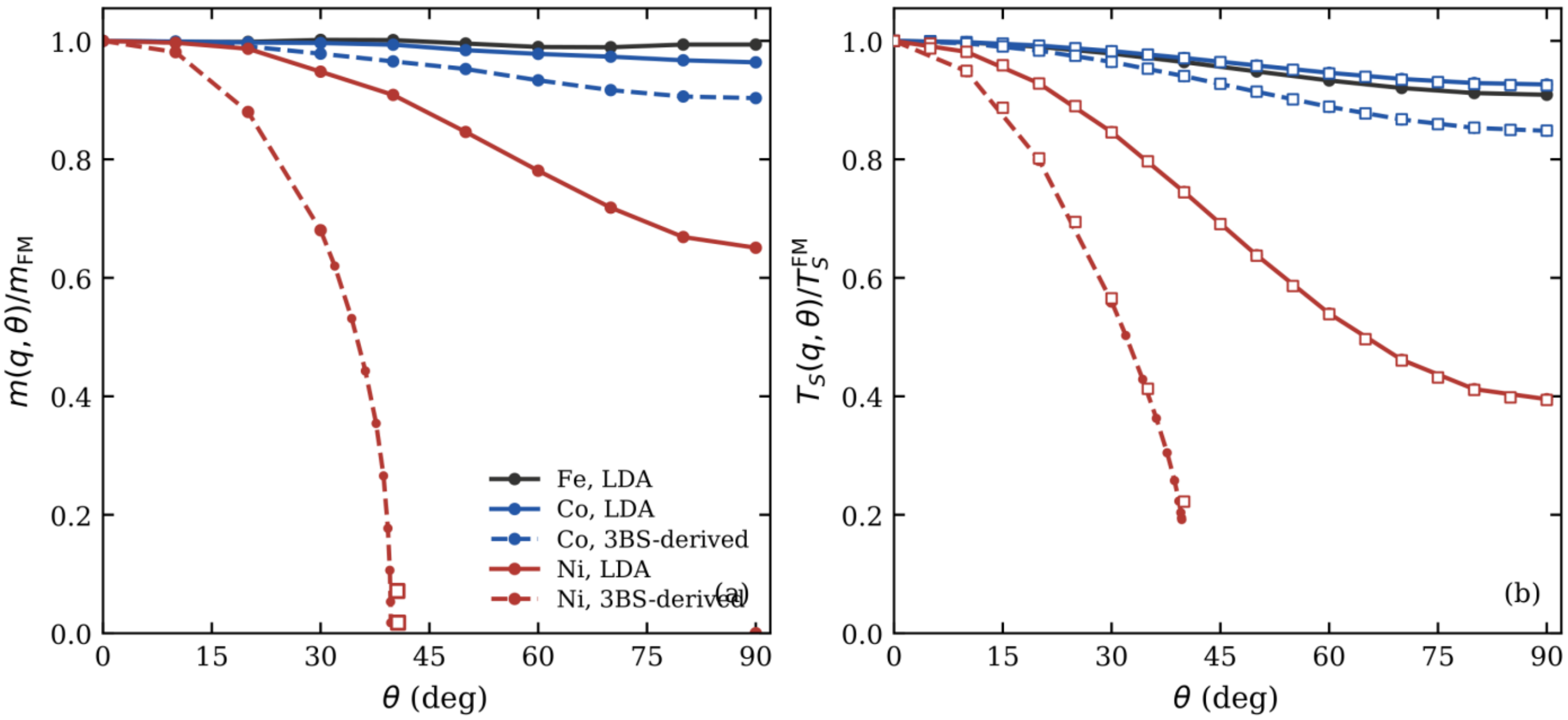

Fig. 6. (a) Relaxed moment at 174 K and (b) configurational Stoner temperature, normalized to their respective ferromagnetic values, as functions of the physical cone angle. Wavevectors: $0.549\ \text{Å}^{-1}$ in Fe, $0.515\ \text{Å}^{-1}$ in Co, and $0.594\ \text{Å}^{-1}$ in Ni, along the directions of Fig. 5. Circles: principal meshes of $24^3$ (Fe, Ni) and $12^3$ (Co); open squares: finer meshes at the same wavevector where available ($36^3$ for Ni, $24^3$ for Co). For the smaller red points near moment collapse in corrected Ni, the cone angle was calculated at fixed moment magnitude. The gap between this branch and the calculated nonmagnetic planar endpoint is not interpolated. Missing roots in (b) are not assigned zero temperature.

The wavevectors in Fig. 6 are comparable in magnitude, but the angle between nearest-neighbor moments also depends on the crystal structure. To compare nearest-neighbor alignment we use

$$
\begin{gathered}
C_1(q, \theta) = 1 - [1 - \gamma_1(\mathrm{q})]\sin^2\theta, \\
\gamma_1(\mathrm{q}) = \frac{1}{z}\sum_{\delta} \cos(\mathrm{q} \cdot \delta).
\end{gathered}
\tag{40}
$$

where $\delta$ connects an atom to its $z$ nearest neighbors. For Co the six in-plane and six out-of-plane neighbors are included in this comparison. For the three wavevectors used in Fig. 6, $\gamma_1$ is 0.707, 0.750, and 0.667 for Fe, Co, and Ni, respectively. At $\theta = 30^\circ$, the three nearest-neighbor correlations are consequently 0.927, 0.938, and 0.917. These spirals have similar nearest-neighbor correlations but different Fourier spectra [Eq. (7)].

For Fe, the magnitude of the moment varies by only about one percent over the entire range of cone angles at this wavevector, and $T_S$ decreases by 9% between the ferromagnetic and planar configurations. For Co the changes are somewhat larger, especially in the corrected bands. The corresponding reductions of the planar moment and Stoner temperature for corrected Co are approximately 10% and 15%, respectively. At these wavevectors Fe and Co retain Stoner temperatures well above their Curie temperatures.

In Ni the suppression of moment formation is much stronger. With the original bands, increasing the cone angle from zero to $90^\circ$ reduces the moment by 35% and the Stoner temperature by 60%. For the corrected bands, the moment at $20^\circ$ remains $0.50\mu_B$, but the Stoner temperature is about 730 K. At $30^\circ$ the moment is still $0.38\mu_B$, while $T_S$ is only 510 K, below the experimental Curie temperature. At the reference temperature the finite-moment branch can be continued to $m = 0.01\mu_B$ at $39.67^\circ$ on the $24^3$ mesh and at $40.68^\circ$ on the $36^3$ mesh. The longitudinal restoring stiffness on this branch tends to zero.

## C. Electronic-temperature dependence of the finite moment

To test whether the moments disappear continuously at the linear Stoner temperature, we calculate the finite-moment free energy as a function of electronic temperature. Figure 7 shows results for corrected Co and Ni. For the planar cases we diagonalize the spiral Hamiltonian at 18 exchange-field amplitudes between 0 and 1.75. The unbinned eigenvalues are used to evaluate the electronic free energy, with the electron number fixed separately at each amplitude and temperature. We interpolate the free energy in $x^2$, fixing its derivative at $x^2 = 0$ by the calculated quadratic coefficient. We select the lowest of the minima found, including $x = 0$. Direct evaluations at the interpolated minima give the moments plotted in Fig. 7. For the conical Ni case we instead follow the self-consistent finite-moment branch at fixed physical angle, with the transverse constraining field included.

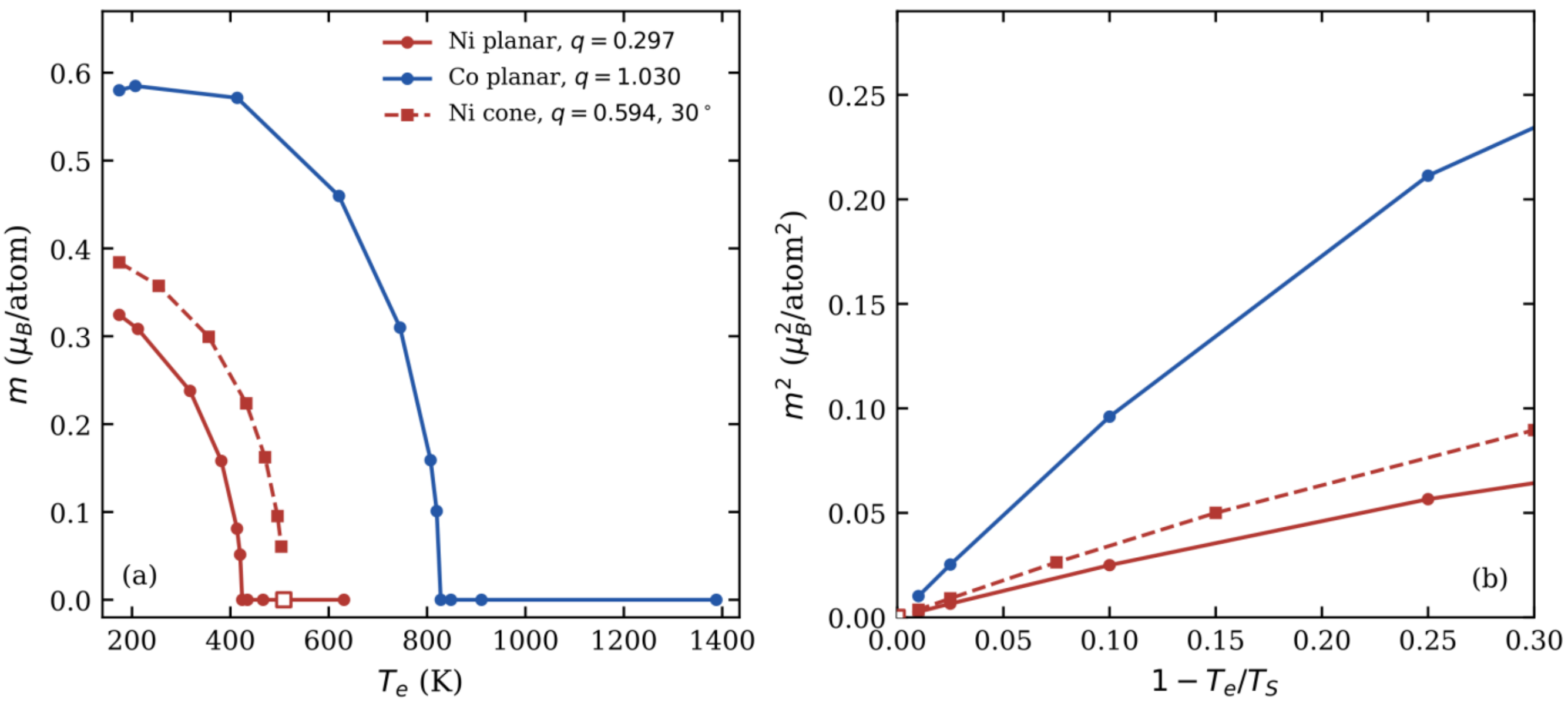

Fig. 7. (a) Electronic-temperature dependence of moments in three representative configurations with 3BS-derived bands: planar Ni at $q = 0.297\ Å^{-1}$ ($36^3$ mesh), planar Co at $q = 1.030\ Å^{-1}$ ($24^3$), and conical Ni at $q = 0.594\ Å^{-1}$ and $\theta = 30^\circ$ ($24^3$). The open square at zero moment denotes the linear instability of the conical configuration, not an independently established global minimum at that temperature. (b) Squared moment near the respective upper Stoner temperatures. The approximately linear variation is consistent with a continuous local onset of moment formation. The wavevector directions are as in Fig. 5.

For the planar Ni and Co spirals the calculated Stoner temperatures are 424 and 828 K, respectively. The moments approach zero continuously within the scanned free-energy range, and the lowest minimum found in the amplitude scan is nonmagnetic above $T_S$. Increasing the meshes from $24^3$ to $36^3$ in Ni and from $12^3$ to $24^3$ in Co changes these temperatures by approximately 4%. The moments at 174 K change from 0.31 to $0.32\mu_B$ in Ni and remain about $0.58\mu_B$ in Co. Direct evaluation of the free energy at the interpolated minima changes the result by at most 0.003 meV/atom on the finer meshes.

For the corrected Ni cone at $30^\circ$, $q = 0.594\ Å^{-1}$, the finite moment decreases from $0.384\mu_B$ at 174 K to $0.224\mu_B$ at 432 K and $0.061\mu_B$ at 504 K, just below $T_S = 509$ K. The free-energy difference $F_{\mathrm{mag}} - F_{\mathrm{NM}}$ rises from $-1.44$ meV/atom to $-0.00061$ meV/atom over this interval. The behavior of $m^2$ near $T_S$ is consistent with Eq. (16). Evaluating the small-amplitude constrained free energy at this instability gives a positive fourth-order coefficient $b = 0.180\ \mathrm{eV}/\mu_B^4$. A positive fourth-order coefficient is also obtained at the linear instability of the $20^\circ$ cone. These calculations give a continuous branch near zero moment. They do not rule out another minimum at finite moment and the same cone angle.

The moment can also disappear discontinuously as the cone angle increases at fixed electronic temperature. In original-band Ni at $q = 0.892\ Å^{-1}$ and 174 K the small-moment stationary branch at the nonmagnetic instability is longitudinally unstable on both $24^3$ and $36^3$ meshes. On the $24^3$ mesh the equality of the finite-moment and nonmagnetic free energies occurs at $58.98^\circ$, with $m = 0.174\mu_B$, and the finite-moment branch loses longitudinal stability at $59.13^\circ$. The nonmagnetic instability is at about $58.46^\circ$. On the finer mesh the moment at the free-energy crossing lies between 0.15 and $0.20\mu_B$. For the corrected Ni bands at the same wavevector the small-amplitude coefficient changes sign between the $24^3$ and $36^3$ meshes; the $48^3$ small-moment calculation is consistent with a locally continuous branch but does not test its global stability. The order of collapse near this low-temperature instability is sensitive to the bands near the Fermi energy.

## D. Magnetic stability at the Curie-temperature scale

We compare moment-formation stability at $T_r$ and the experimental $T_C$ by evaluating the quadratic coefficient $a(q, \theta, T_e)$ at these temperatures. Figure 8 shows the boundary of the negative quadratic coefficient for each of the five band models. For these calculations the inverse response is evaluated directly at the two temperatures on $36^3$ meshes for Fe and Ni and $24^3$ meshes for Co, at every commensurate wavevector along the indicated paths. When both $K(0)$ and $K(q)$ are negative, the nonmagnetic state is unstable for all cone angles and the plotted upper boundary is $90^\circ$. Where $K(q)$ becomes positive, the boundary is obtained from Eq. (15). When there is a single upper crossing, $a(q, \theta, T_C) < 0$ means $T_S > T_C$. The figure shows the sign of $a$ itself, so no assumption about the number of crossings is needed.

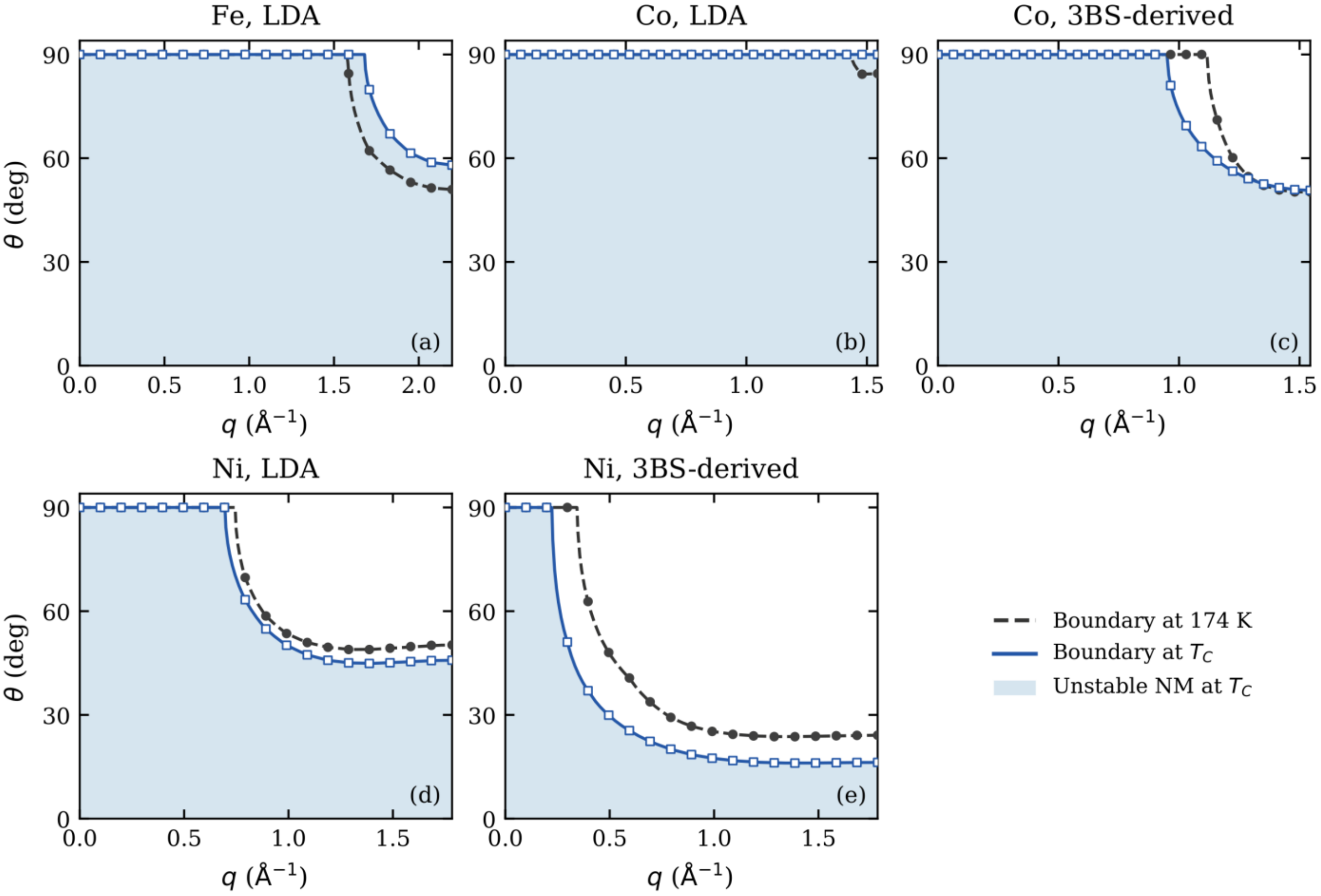

Fig. 8. Boundary of the nonmagnetic linear instability in the $(q, \theta)$ plane at 174 K (dashed line) and at the experimental $T_C$ (solid line). Shaded areas have $a(q, \theta, T_C) < 0$; outside them the nonmagnetic state is linearly stable against moment formation in that spiral at $T_C$. Filled circles and open squares denote direct response calculations at the two temperatures, respectively. Curves use linear interpolation of $K(q, T_e)$ between sampled wavevectors. The meshes are $36^3$ for Fe and Ni and $24^3$ for Co. Directions are [100] for Fe and Ni and [0001] for Co, as in Fig. 5. An upper angle of $90^\circ$ indicates instability at all smaller angles, with the planar endpoint unstable or marginal. These are electronic stability diagrams, not equilibrium magnetic phase diagrams.

With the original Co bands, the nonmagnetic state is unstable for all angles along the axial path at $T_e = T_C$. With the corrected bands, the wavevector where $K(q, T_e)$ changes sign in a planar spiral is about $1.12\ \text{Å}^{-1}$ at 174 K and $0.95\ \text{Å}^{-1}$ at 1388 K (interpolation between adjacent calculated wavevectors). For Ni the analogous wavevector at 174 K is approximately $0.75\ \text{Å}^{-1}$ for the original bands and $0.35\ \text{Å}^{-1}$ for the corrected bands. At 631 K the latter decreases further to about $0.22\ \text{Å}^{-1}$. For corrected Ni at $q = 0.594\ \text{Å}^{-1}$ the limiting angle decreases from $40.7^\circ$ at 174 K to $25.5°$ at 631 K. The latter corresponds to $C_1 \simeq 0.938$ according to Eq. (40). The low-temperature moment is still substantial at this angle, and the nearest-neighbor moments are strongly aligned.

The angular boundary need not move toward smaller angles on heating in every material. In the present Fe model the negative quadratic coefficient extends to somewhat larger angles at $T_C$ than at 174 K near $H$. The bare susceptibility and its wavevector dependence can change nonmonotonically with electronic temperature. Together with the discrepancy at $H$, this nonmonotonic behavior limits the interpretation of large-wavevector Fe results. Over the sampled configurations the suppression of $T_S$ is strongest in Ni; corrected Co becomes sensitive at larger wavevectors.

## VI. Self-consistent VASP calculations

We compare the frozen-band results with self-consistent density-functional calculations using VASP [25] in LDA and GGA for bcc Fe, fcc Ni, and both fcc and hcp Co. For the cubic metals we calculate planar spin spirals at 300 K and follow the moments as a function of electronic temperature at selected wavevectors. For hcp Co we calculate axial spirals at 300 K, including the two-sublattice antiferromagnetic configuration. The hcp calculations can be compared with the tight-binding model for the same crystal structure; fcc Co is the equilibrium structure near $T_C$.

### A. Reduction of the exchange-correlation field

We use $\alpha$ to denote the scaling of the spin-dependent exchange-correlation potential. In a collinear calculation,

$$
\begin{gathered}
V_{\mathrm{xc}}^{0}(\mathrm{r}) = \tfrac{1}{2}\left[V_{\mathrm{xc},\uparrow}(\mathrm{r}) + V_{\mathrm{xc},\downarrow}(\mathrm{r})\right], \\
\Delta V_{\mathrm{xc}}(\mathrm{r}) = V_{\mathrm{xc},\downarrow}(\mathrm{r}) - V_{\mathrm{xc},\uparrow}(\mathrm{r}), \\
V_{\mathrm{xc},\uparrow}^{(\alpha)} = V_{\mathrm{xc}}^{0} - \tfrac{\alpha}{2}\Delta V_{\mathrm{xc}}, \\
V_{\mathrm{xc},\downarrow}^{(\alpha)} = V_{\mathrm{xc}}^{0} + \tfrac{\alpha}{2}\Delta V_{\mathrm{xc}}.
\end{gathered}
\tag{41}
$$

In a noncollinear calculation the corresponding operation is to multiply the exchange-correlation field vector by $\alpha$ without changing its direction or the spin-independent potential at a given density. The original potential corresponds to $\alpha = 1$ in each approximation. Both charge and spin densities can change during self-consistency. Changing from LDA to GGA is not equivalent to changing $\alpha$: the spin-independent potential, the exchange field, and their density dependence can all change. Varying $\alpha$ tests the sensitivity of moment formation to the exchange field without calculating the 3BS self-energy or independently correcting the occupied $d$ bandwidth.

We use the scaled-potential calculations for moments and spectra, not for magnetic free-energy differences. If only the spin-dependent potential is scaled, the usual density-functional energy need not be stationary with respect to the resulting density. Energy comparisons for different self-consistent solutions below are restricted to the unscaled potential. The VASP lattice constants were a = 2.861 Å for bcc Fe, a = 3.530 Å for fcc Ni, and a = 2.5071 Å and c = 4.0686 Å for hcp Co. For fcc Co, we used $a = 3.545$ Å. A plane-wave cutoff of 400 eV and Fermi–Dirac occupations were used. The k-point meshes were generated with a target spacing of approximately $2\pi \times 0.025 \text{Å}^{-1}$, giving $20^3$ points for the cubic structures and $18 \times 18 \times 10$ points for hcp Co. The electronic temperature was set through the Fermi–Dirac occupation width, equal to the electronic temperature multiplied by the Boltzmann constant (0.025852 eV at 300 K). The spin-spiral calculations omitted spin-orbit coupling. Their local moments were obtained from the atom-projected magnetization with LORBIT = 11. Convergence tests for selected Fe, Co, and Ni configurations show that increasing the k-point density or the plane-wave cutoff changes the extrapolated collapse temperatures by less than 3% (Table S1).

Table VI. Ferromagnetic spin moment $m$ ($\mu_B$/Ni) and candidate spin splitting $\Delta_L$ (eV) of the selected band pair at $L$ in fcc Ni, from collinear LDA and GGA calculations. The band structures were calculated from self-consistent densities at an electronic temperature of 300 K.

| | $m$ **($\mu_B$/Ni)** | | $\Delta_L$ **(eV)** | |
|---|---|---|---|---|
| $\alpha$ | **LDA** | **GGA** | **LDA** | **GGA** |
| 1.0 | 0.612 | 0.631 | 0.662 | 0.761 |
| 0.9 | 0.603 | 0.611 | 0.579 | 0.653 |
| 0.8 | 0.562 | 0.600 | 0.476 | 0.561 |
| 0.7 | 0.486 | 0.532 | 0.358 | 0.431 |
| 0.6 | 0.450 | 0.474 | 0.281 | 0.326 |
| 0.5 | 0.319 | 0.411 | 0.164 | 0.233 |

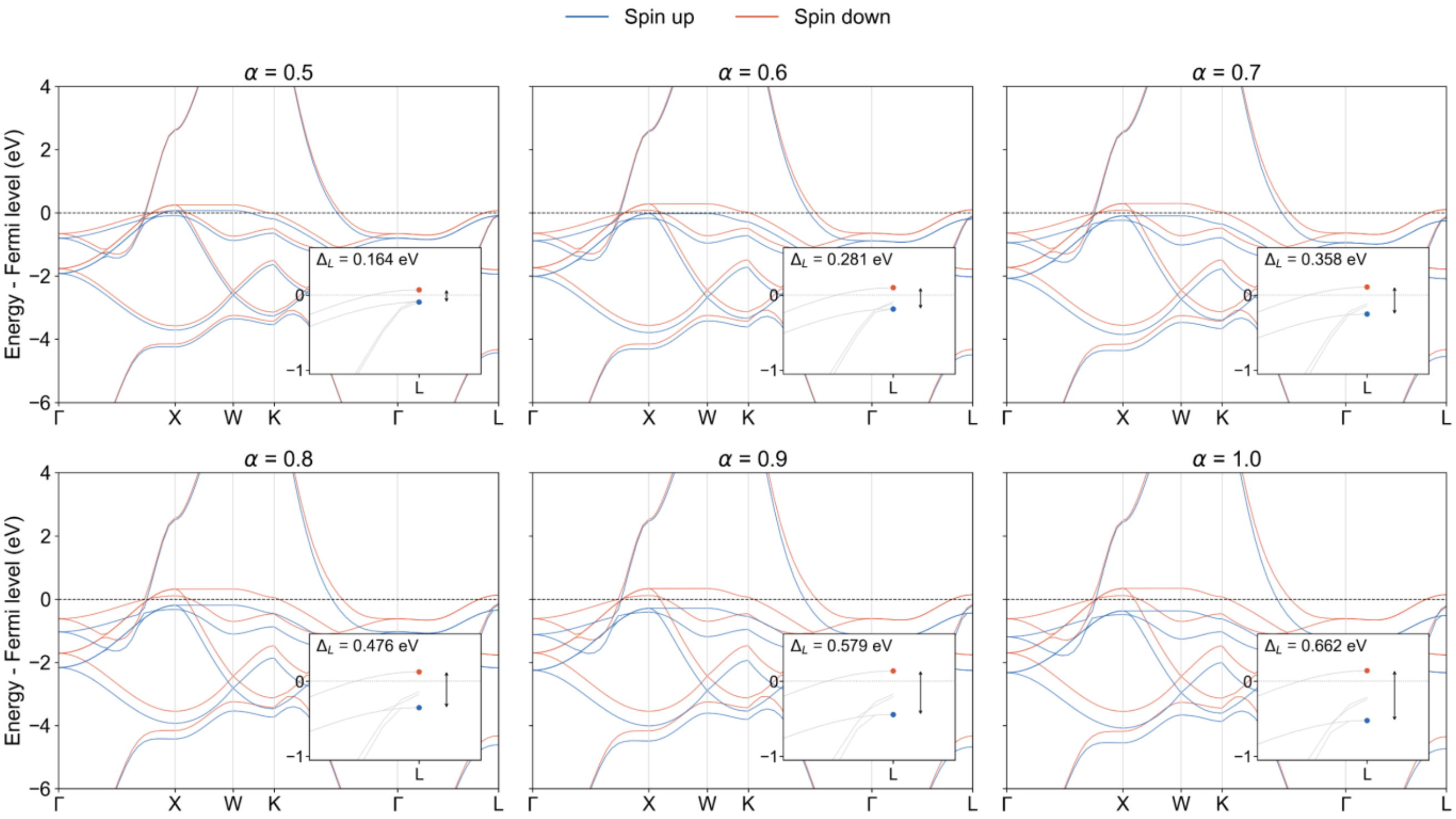

Fig. 9. Spin-resolved LDA band structures of ferromagnetic fcc Ni for six exchange-field scaling factors. Energies are measured relative to the Fermi level of each calculation. Insets identify the candidate splitting of the selected band pair at $L$ (Table VI). The GGA values in the table refer to the corresponding candidate splitting; the GGA band dispersions are not shown.

For unscaled Ni the candidate splitting at $L$ is 0.662 eV in LDA and 0.761 eV in GGA (Table VI), whereas the two ferromagnetic moments differ by only $0.019\mu_B$. The measured splitting is $0.31 \pm 0.03$ eV [17]. With $\alpha = 0.6$ the calculated splittings are 0.281 and 0.326 eV, respectively, both within the experimental interval to the accuracy of the reported values, provided the states have the same orbital character. In both approximations the splitting decreases by about 57%, while the moment decreases by about 25%. Although the unscaled moments are close to experiment, both exchange splittings are too large. Reducing the splitting to the experimental range gives moments below the experimental ground-state value. We use $\alpha = 0.6$ in Ni to compare moment stability at approximately the measured splitting. No experimental calibration of $\alpha$ is made for Fe or Co.

## B. Ferromagnetic collapse temperature of Ni

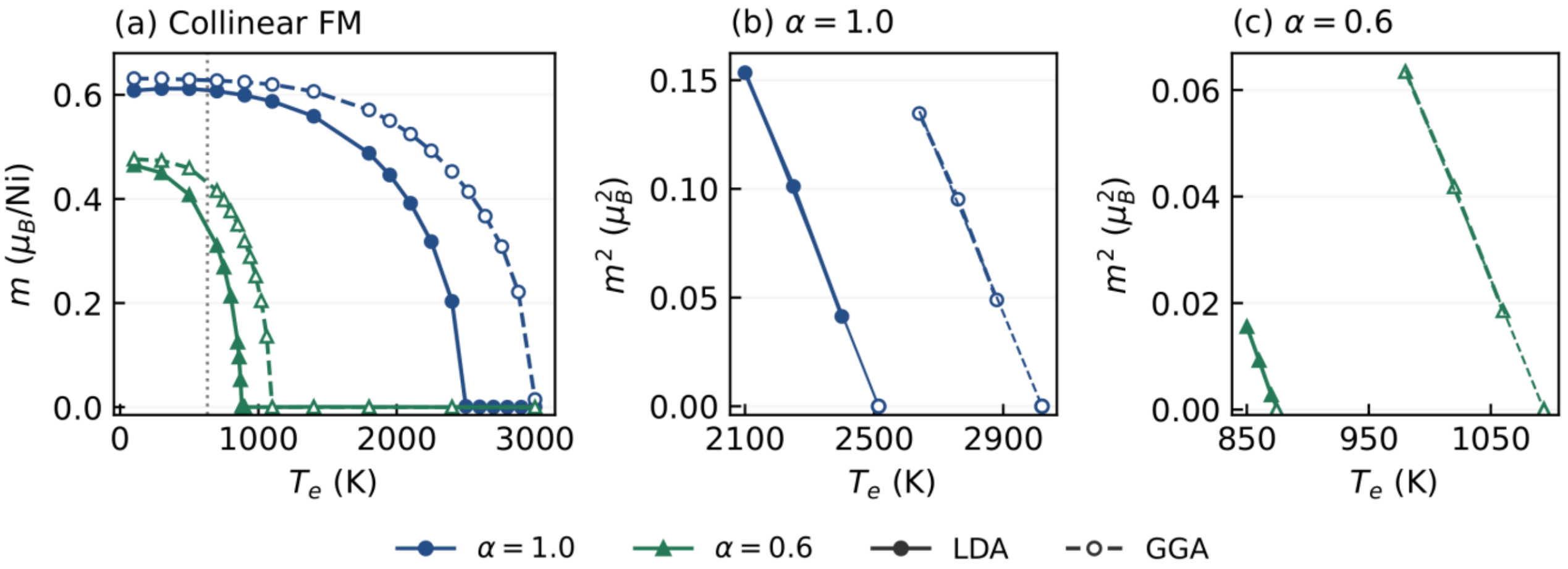

Fig. 10. (a) Ferromagnetic spin moment of Ni as a function of electronic temperature in collinear LDA (filled symbols, solid lines) and GGA (open symbols, dashed lines). The vertical dotted line indicates the experimental $T_C$. (b), (c) Linear extrapolations of $m^2$ from the last three clearly magnetic points. Fit intervals for LDA: 2100–2400 and 850–870 K; for GGA: 2640–2880 and 980–1060 K, at $\alpha = 1$ and 0.6, respectively. Open endpoints at $m^2 = 0$ are extrapolations, not calculated nonmagnetic roots.

Figure 10 shows the electronic-temperature dependence of the uniform Ni moment. With the original potentials the substantial moment is lost between 2400 and 2500 K in LDA and between 2880 and 3000 K in GGA. With $\alpha = 0.6$, the corresponding intervals are 870–880 and 1060–1100 K. Linear extrapolations of $m^2$ from the last three clearly magnetic points give approximately 2510 and 874 K for LDA and 3020 and 1094 K for GGA. The unscaled extrapolations extend slightly beyond the observed collapse intervals. We denote the VASP estimates from the finite-moment curves by $T_{\text{col}}$, distinguishing them from the linear Stoner temperatures of the tight-binding models $T_S$. An identification of $T_{\text{col}}$ with $T_S$ requires an independent demonstration of continuous moment collapse at the nonmagnetic instability.

The reduction of the collapse temperature is much stronger than the reduction of the low-temperature moment in both approximations. Even after the splitting is brought close to the measured value, the two calculated collapse scales differ by about 220 K. The scaled LDA and GGA values are about $1.4T_C$ and $1.7T_C$, respectively, compared with $1.46T_C$ for $T_S^{\text{FM}}$ in the 3BS-derived tight-binding model. Agreement in the splitting of one band pair does not fix the electronic-temperature dependence of the moment, which depends on the full spectrum and exchange response.

## C. Moment formation in planar spin spirals

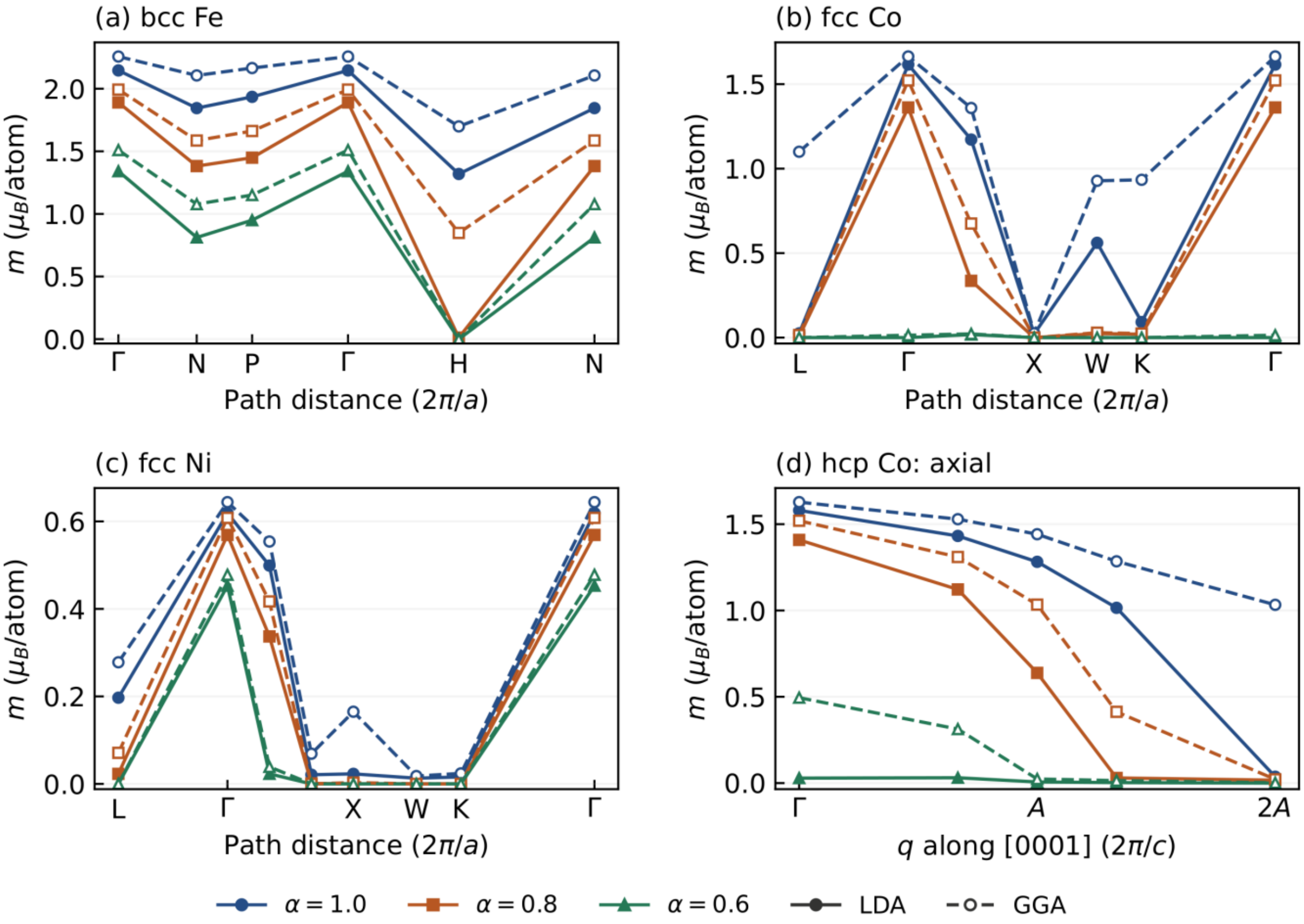

Fig. 11. Self-consistent local spin moments of planar spin spirals in bcc Fe, fcc Co, fcc Ni, and hcp Co at $T_e = 300$ K for three exchange-field scaling factors. Filled symbols and solid lines: LDA; open symbols and dashed lines: GGA. For the cubic metals, the horizontal axes follow the reciprocal-space paths, with distances in units of $2\pi/a$. In hcp Co, $q$ is along [0001], with the interplane angle $qc/2$ ranging from $0^\circ$ at $\Gamma$ to $180^\circ$ at $2A$. At the tested GGA points showing initialization dependence, the plotted values correspond to the larger-moment results (Table S2). The connecting lines do not locate a moment-collapse boundary.

Figure 11 compares the moments of planar spirals in LDA and GGA. The Ni moment is more sensitive to relative rotations than the Fe moment, consistent with the local rotation calculations of Ref. [4] and the constrained calculations of Ref. [8]. Moment disappearance along [001] in Co and Ni was also found in Ref. [9].

In bcc Fe the unscaled LDA moment decreases from $2.15\mu_B$ in the ferromagnet to $1.32\mu_B$ at $H$, while the corresponding GGA moments are 2.26 and $1.70\mu_B$. The moments remain nonzero but decrease substantially at $H$. Both approximations give a finite moment at $H$, consistent with the KKR result of Ref. [7] and in contrast to the original LDA tight-binding model. Reducing $\alpha$ to 0.8 almost removes the moment at $H$ in LDA, but a moment of $0.85\mu_B$ is obtained in GGA with the larger initial moment. The ferromagnetic moments remain close to 1.9 and $2.0\mu_B$, respectively. At $\alpha = 0.6$ the moment at $H$ is almost absent in both approximations, while substantial moments remain at $N$ and $P$.

In fcc Co the differences between LDA and GGA are particularly pronounced. At $\alpha = 1$ the uniform moments are 1.62 and $1.66\mu_B$, respectively, but at $L$ the LDA solution has a moment of only $0.025\mu_B$ while GGA gives $1.10\mu_B$. At $K$ the GGA moment is $0.93\mu_B$, compared with about $0.1\mu_B$ in LDA. At $W$ the two moments are 0.56 and $0.93\mu_B$, while at $X$ both are small. The moment increases again from $X$ to $W$ in both approximations. At $\alpha = 0.8$ the GGA moment halfway from $\Gamma$ to $X$ is $0.68\mu_B$, about twice the LDA value, whereas the moments at $L$, $W$, and $K$ are small in both approximations. At $\alpha = 0.6$ neither approximation gives a substantial uniform fcc moment.

The moment of hcp Co also depends strongly on the functional. At $\alpha = 1$, GGA gives $1.03\mu_B$ at $2A$, where the moments on the two sublattices are antiparallel; LDA gives only $0.037\mu_B$. The GGA result is close to the original hcp LDA tight-binding value of $1.09\mu_B$ at 174 K. At $\alpha = 0.8$ the moment at $A$ remains $1.03\mu_B$ in GGA and $0.64\mu_B$ in LDA; at $2A$ both solutions have small moments. At $\alpha = 0.6$ the uniform hcp GGA moment is still $0.495\mu_B$ for the larger initialization, whereas the fcc GGA moment is only $0.014\mu_B$ and the hcp LDA moment is $0.029\mu_B$. In hcp GGA the moment is strongly suppressed by further rotation and is nearly absent at $A$. Thus at $\alpha = 0.6$ even the uniform Co moment depends on crystal structure. These moment calculations do not determine the relative structural or magnetic free energies. We have no electronic-temperature scans for hcp Co.

In fcc Ni, at one-third of $\Gamma X$, the LDA moment decreases from 0.50 to $0.34\mu_B$ as $\alpha$ is reduced to 0.8, while in GGA it decreases from 0.55 to $0.42\mu_B$. At $\alpha = 0.6$ the moments at this wavevector are only 0.023 and $0.039\mu_B$ at 300 K, whereas the uniform spiral moments are 0.45 and $0.48\mu_B$. For this spiral eight of the twelve nearest neighbors make an angle of $60^\circ$ with the reference moment and the other four are parallel, giving $C_1 = 2/3$ in Eq. (40). Appreciable nearest-neighbor alignment is thus insufficient to maintain a substantial moment at the smaller splitting. At $L$, GGA retains a larger moment than LDA at $\alpha = 1$ and 0.8, but the moment disappears in both at $\alpha = 0.6$. GGA also gives a small but distinct moment at $X$ with the original potential, in contrast to the LDA solution.

In a scalar Stoner approximation with fixed nonmagnetic bands and a local Stoner exchange energy $-Im^2/4$ (with $m$ expressed in units of $\mu_B$), the inverse response has the form

$$K_\alpha(\mathrm{q}, T_e) = [\chi^0(\mathrm{q}, T_e)]^{-1} - \frac{\alpha I}{2}. \tag{42}$$

Here $\chi^0$ is the nonmagnetic bare spin susceptibility in the normalization of Eq. (4). Reducing $\alpha$ raises the inverse susceptibility by the same amount at each wavevector in this approximation, but the initial distance from the Stoner instability differs between wavevectors. Thus a small change in the field can remove moment formation in one configuration without appreciably changing the moment in another. The actual LDA and GGA response operators can differ in both the electron-hole susceptibility and the exchange-correlation kernel. The finite-moment results do not determine either contribution separately or establish that the change in the inverse response is independent of wavevector.

## D. Electronic-temperature dependence at finite wavevectors

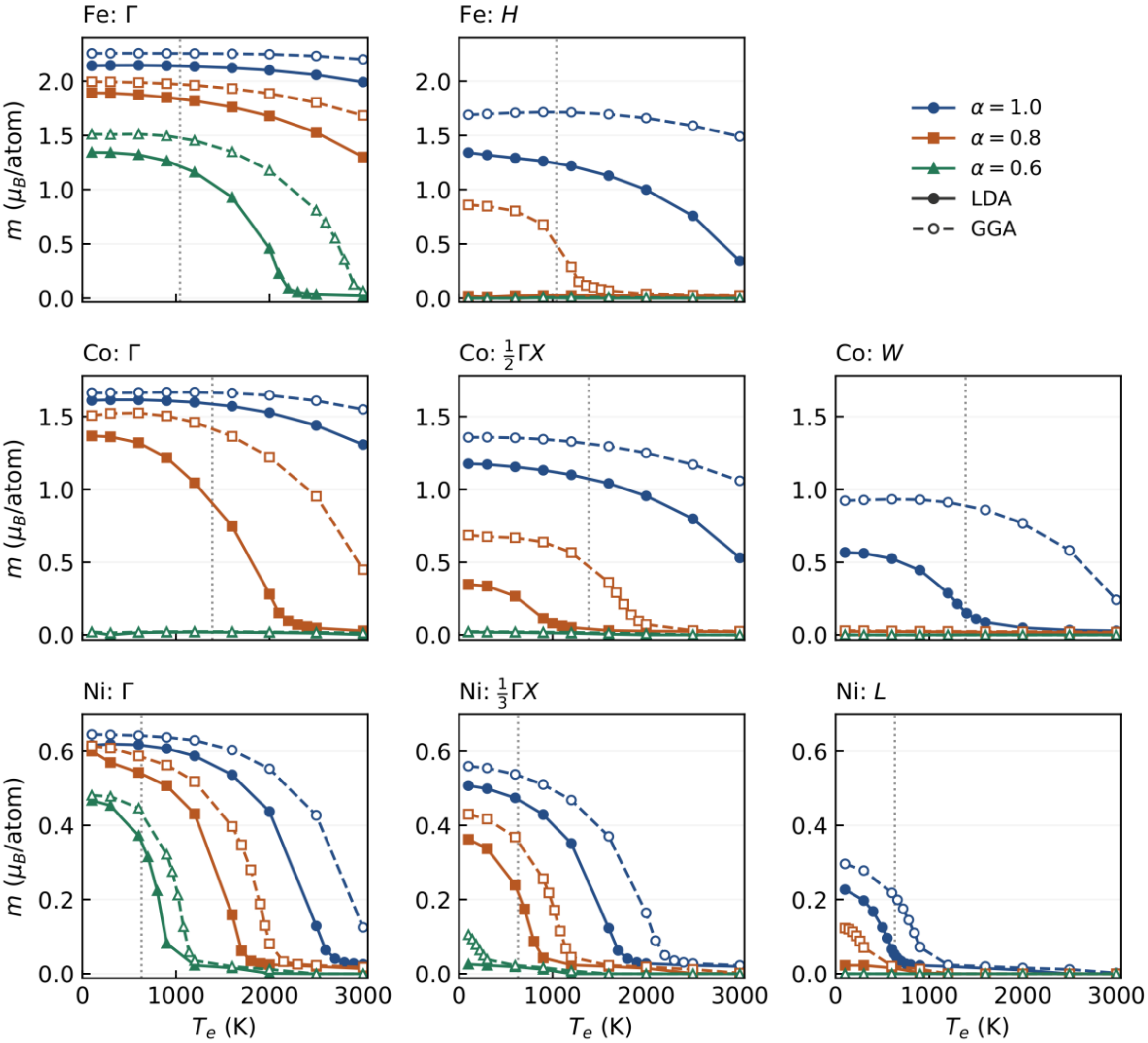

Fig. 12. VASP local moments in LDA and GGA at fixed planar spiral wavevectors as a function of electronic temperature, with the initializations used in the temperature scans. Symbols and lines are as in Fig. 11. Each row uses a common moment scale. The vertical dotted lines indicate the experimental Curie temperatures of Fe, Co, and Ni. The curves contain no averaging over moment directions. Small residual moments are retained.

For several configurations, the GGA moment depends strongly on the initial spin polarization (Supplemental Material, Table S2). These results alone do not establish the existence of two locally stable free-energy minima. Constrained free-energy and response calculations are needed to determine the local stability of the solutions and their relation to the linear Stoner instability.

Figure 12 shows the moments at selected wavevectors as functions of electronic temperature. The temperature scans have not been repeated systematically with both initial moments. Collapse scales estimated by extrapolating the squared moments, together with the corresponding fit windows, are given in the Supplemental Material (Tables S3 and S4). These estimates depend on the fitting interval and do not determine the order of the transition.

For unscaled GGA Ni at $\Gamma$, the spiral moment remains 0.125 μB/Ni at 3000 K, while the independent collinear calculation yields a small moment. In additional tests using the same structure, functional, electronic temperature, plane-wave cutoff, and symmetry setting, increasing the k-point mesh from $20 \times 20 \times 20$ to $32 \times 32 \times 32$ changes the final projected moments only slightly (Table S5). As in the cases discussed in Table S2, the noncollinear GGA moment depends on the initial spin polarization. The origin of the difference between the collinear and noncollinear results remains unresolved.

In bcc Fe with $\alpha = 1$, both functionals retain a substantial moment at $H$ at the Curie-temperature scale and even at 3000 K, where the moments are $0.34\mu_B$ in LDA and $1.49\mu_B$ in GGA. The relative increase of the high-wavevector moment in GGA is much larger than for the ferromagnet. At $\alpha = 0.8$ the LDA moment at $H$ is already small at 100 K, whereas in GGA it decreases from $0.86\mu_B$ at 100 K to $0.29\mu_B$ at 1200 K and reaches the residual regime at higher temperature. The estimated collapse scale is about 1300 K. At the same $\alpha$ the uniform moment remains large throughout the scan in both approximations.

In fcc Co with $\alpha = 1$, the LDA collapse scale at $W$ is about 1500–1650 K, while GGA retains $0.24\mu_B$ even at 3000 K. At $\alpha = 0.8$ the moment at $W$ is small in both approximations, although the uniform moment survives to temperatures well above $T_C$. Halfway from $\Gamma$ to $X$, LDA gives a collapse scale of about 1050 K and GGA about 1880 K. The position of this scale relative to $T_C = 1388$ K therefore depends on the functional. The GGA moment at 1200 K is still $0.57\mu_B$ at this wavevector. In both calculations the collapse scale halfway to $X$ is much smaller than that of the ferromagnet.

In fcc Ni with $\alpha = 1$, the collapse scale decreases from about 2550 K in the LDA spiral $\Gamma$ run to about 1670 K at one-third of $\Gamma X$ and 640 K at $L$. The corresponding GGA scales are above 3000, about 2130, and about 940 K. The unscaled LDA moment at $L$ is therefore close to collapse at $T_C$, but the GGA moment at 660 K is still $0.20\mu_B$. At $\alpha = 0.8$ the collapse scale at $L$ in GGA falls below 400 K, while at one-third of $\Gamma X$ it is about 1160 K, compared with 830 K in LDA. At $\alpha = 0.6$ the uniform GGA spiral collapses near 1110 K, whereas at one-third of $\Gamma X$ the GGA moment decreases from $0.105\mu_B$ at 100 K to $0.039\mu_B$ at 300 K and $0.023\mu_B$ at 600 K. The extrapolated scale of about 320–370 K is only an estimate for this small-moment solution. LDA gives only residual moments at the same wavevector from 100 K onwards.

The temperature scans establish the variation of the electronic collapse scale among the sampled configurations. They do not give the linear Stoner temperature. In particular, there are no corresponding temperature scans for the larger-moment GGA solutions at fcc Co $L$ and $K$, Ni $X$, and hcp Co $2A$.

### E. Unequal moment magnitudes in Ni

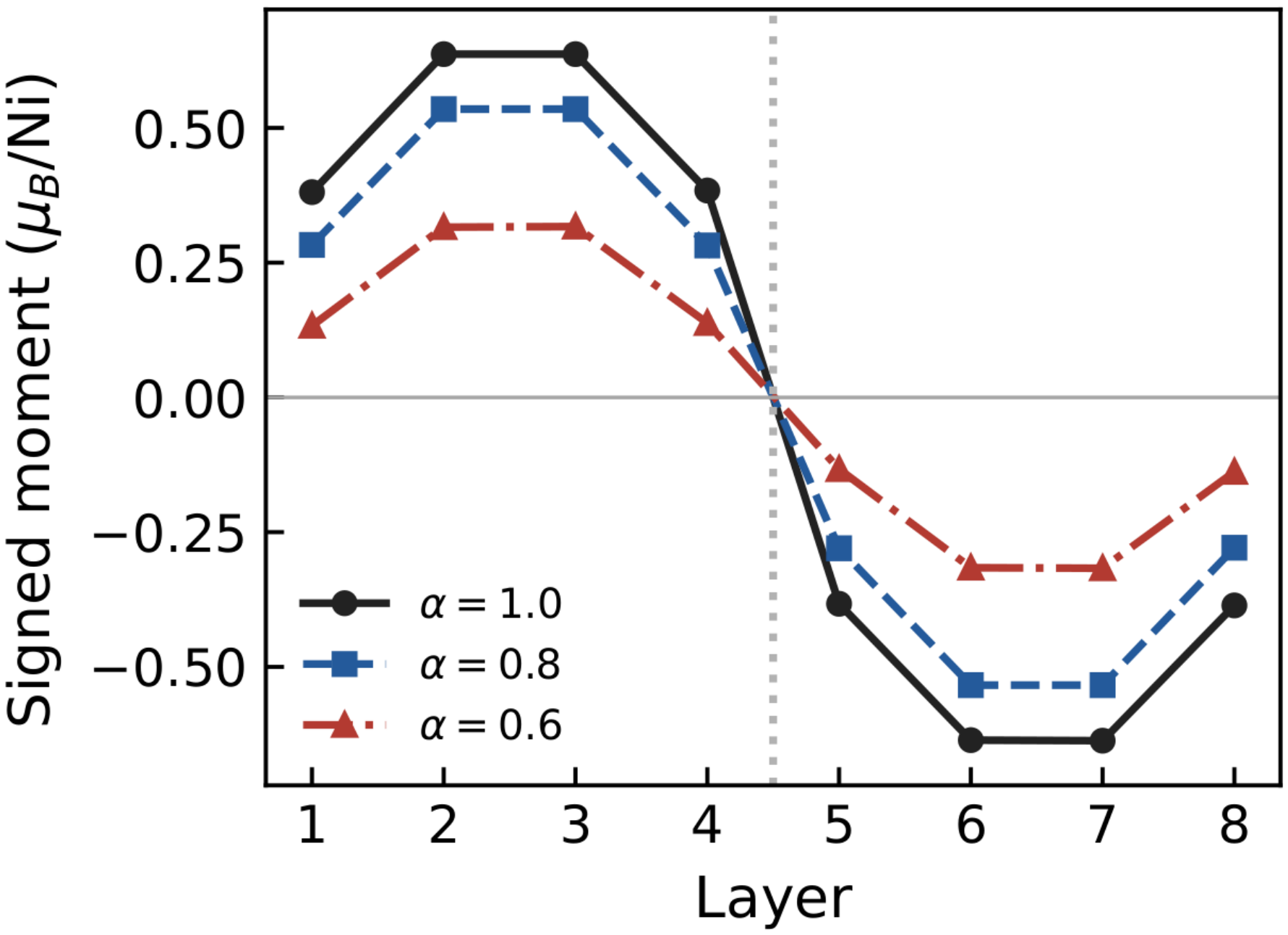

Fig. 13. Signed Ni layer moments in the collinear ↑↑↑↑↓↓↓↓ configuration for the three exchange-field scales. The dotted line marks one interface between antiparallel blocks. There is a second interface across the periodic boundary if the eight-layer sequence is repeated. The calculations were performed within LDA at an electronic temperature of 300 K.

The moments need not have equal magnitudes when the magnetic configuration contains inequivalent sites. Consider a collinear Ni configuration of four parallel layers followed by four antiparallel layers. Although the net moment is nearly zero, the magnitudes of the layer moments differ considerably (Fig. 13). With the original potential the moments inside the blocks are about $0.64\mu_B$, compared with $0.38\mu_B$ at their boundaries. Reducing the exchange field to $\alpha = 0.6$ gives about $0.32\mu_B$ inside the blocks and $0.14\mu_B$ at the boundaries. Thus the reduction of the exchange field strengthens the relative suppression of the moment at the interfaces. Parallel alignment within a block favors moment formation even when the magnetization of the entire configuration vanishes. Neither a common moment magnitude nor the net magnetization describes the variation of moment magnitude across the layers. No collapse temperature was calculated for this layered configuration, and the corresponding LDA–GGA comparison is not available.

## VII. Discussion

### A. Configurational dependence of the Stoner temperature

The large ferromagnetic Stoner temperatures in Gunnarsson’s calculations [1] and in our original-band calculations describe the stability of parallel moments. To determine whether the separation of $T_S$ and $T_C$ survives relative rotations, we need the response at nonzero wavevectors.

The change in the quadratic coefficient caused by relative rotations follows directly from the nonmagnetic inverse response. For a Bravais lattice, Eq. (7) can be written as

$$a_{\mathcal{C}}(T_e) - K(0, T_e) = \sum_{\mathrm{q} \neq 0} [K(\mathrm{q}, T_e) - K(0, T_e)] \, w_{\mathcal{C}}(\mathrm{q}). \tag{43}$$

Relative rotations transfer Fourier weight from the uniform component to finite wavevectors. Where $K(\mathrm{q}, T_e) > K(0, T_e)$ this raises the quadratic coefficient and weakens the moment-formation instability. For example, two planar spirals at different nonzero wavevectors can both have zero magnetization, yet one can have nearly parallel neighbors and a Stoner temperature close to $T_S^{\mathrm{FM}}$ while the other does not support a magnetic solution.

For a configuration with uniform weight $w_0 = w_{\mathcal{C}}(0) < 1$, let $\overline{K}_{\neq 0}$ be the inverse response averaged over the normalized nonzero-wavevector spectrum. If $K(0, T_e) < 0$ and $\overline{K}_{\neq 0} > 0$, the criterion for a linear moment-formation instability is

$$w_0 > \frac{\overline{K}_{\neq 0}}{\overline{K}_{\neq 0} - K(0, T_e)}. \tag{44}$$

This threshold holds at fixed normalized nonzero-wavevector spectrum. It reduces to Eq. (15) for a conical spiral, where $w_0 = \cos^2\theta$ and $\overline{K}_{\neq 0} = K(\mathrm{q}, T_e)$. It cannot be expressed in terms of magnetization alone.

The absence of a moment at $H$ in the Fe tight-binding model contrasts with the survival of the moment up to 3000 K in both unscaled VASP functionals. Their different responses to field reduction at $H$ show the sensitivity of the finite-wavevector results to the electronic approximation.

The conical Ni calculation with the 3BS-derived bands gives $T_S < T_C$ while the low-temperature moment is still substantial. In fcc Co the collapse scale at the midpoint of $\Gamma X$ for $\alpha = 0.8$ lies below $T_C$ in LDA and above it in GGA, whereas both approximations give nearly nonmagnetic solutions at $W$. The ferromagnetic Stoner temperature is therefore not a lower bound on the collapse temperatures of other configurations.

## B. Role of electronic correlations

At $T_e = T_C$ the uniform instability of Ni with the 3BS-derived bands is weak: $\chi_{BB}^0/Q = 1.04$, compared with 1.51 for the original bands. A small transfer of Fourier weight to wavevectors with positive inverse susceptibility can then stabilize the nonmagnetic state. At $q = 0.594\ \text{Å}^{-1}$, the limiting cone angle is only $25.5^\circ$ at 631 K (Fig. 8). The corrected Co model has a stronger uniform instability and retains moments over a larger part of the sampled spiral paths.

The changes in $T_S$ reflect changes in both the exchange-field matrix elements and $Q$ (Sec. IV); they do not isolate the effect of the self-energy at fixed magnetic interaction. Although the corrected Ni splittings at $L$ and $X$ are closer to experiment, the occupied $d$ bandwidth remains too large. A quantitative correlated calculation requires the noncollinear self-energy and its magnetic response vertex.

The reduced exchange field and the 3BS band correction both weaken moment formation in Ni. They act differently on the electronic Hamiltonian. Even when the calculated splitting at $L$ is within the experimental interval, LDA and GGA give different uniform moments and collapse temperatures, and neither agrees quantitatively with the 3BS-derived model. A correlated calculation of the magnetic response must reproduce the nonmagnetic spectrum and its matrix elements as well as the spin splitting. The LDA–GGA differences cannot be identified with a many-body self-energy or a particular change of $\alpha$.

## C. Linear Stoner temperature and finite-moment collapse

The continuous and discontinuous moment collapses in the Ni tight-binding model illustrate the distinction between the linear Stoner temperature and the disappearance of a magnetic minimum. In the continuous case the longitudinal restoring stiffness tends to zero [Eq. (17)]; in the discontinuous case a magnetic minimum can survive at positive $a_{\mathcal{C}}$. This is consistent with the coexistence of magnetic and nonmagnetic solutions and the decrease of longitudinal stiffness with increasing angle found in Ref. [8].

For the GGA solutions obtained from different initial moments, the temperatures of disappearance are not known separately. In fcc Co at $L$ and $K$, the low-moment solutions have higher electronic free energies than the large-moment solutions. The energies alone do not determine the nonmagnetic susceptibility or the longitudinal stiffness of either solution. Without these quantities and the constrained free energy we cannot identify the VASP collapse temperature $T_{\mathrm{col}}$ with the linear Stoner temperature $T_S$.

### D. Implications for theories of metallic magnetism

For a model with variable moment magnitudes, the quadratic free energy near the nonmagnetic state must reproduce the wavevector and electronic-temperature dependence of the inverse susceptibility. The ferromagnetic moment, exchange splitting, and uniform susceptibility constrain only part of this response. Even the long-wavelength spin-wave stiffness of the ferromagnet gives no criterion for moment formation at large wavevectors.

A configuration-dependent Stoner temperature does not require a configuration-dependent Stoner parameter. Even with a local, constant Stoner interaction, the bare susceptibility depends on wavevector. In a magnetic Hamiltonian with variable moment magnitudes, nonlocal quadratic interactions can give the same dependence. The nonlinear terms are also needed to describe the finite moments and the possible coexistence of magnetic and nonmagnetic minima. These terms may depend on the relative moment directions and cannot be determined from infinitesimal rotations about the ferromagnetic state alone.

The Heisenberg approximation with fixed moment magnitude is appropriate only over configurations and temperatures for which the moments remain nearly constant and the longitudinal restoring stiffness is sufficiently large. The moment $m(\mathrm{q}, \theta, T_e)$ and the linear Stoner criterion test different aspects of this approximation. Neither a large ferromagnetic moment nor a large $T_S^{\mathrm{FM}}$ establishes its validity throughout the Brillouin zone.

### E. Implications for high-throughput searches of magnetic materials

In a high-throughput (HTP) search the ferromagnetic moment, exchange splitting, and Stoner temperature can be supplemented by the moments or nonmagnetic susceptibilities at representative finite wavevectors. These wavevectors should be chosen according to the crystal structure; a single antiferromagnetic configuration is not sufficient. In unscaled Ni the estimated collapse scale decreases by nearly a factor of four from $\Gamma$ to $L$ in LDA and by at least a factor of three over the sampled temperatures in GGA.

The exchange-field scaling of Eq. (41) tests the sensitivity to the electronic approximation without a many-body self-energy calculation for each material. In the scalar approximation of Eq. (42), the critical scaling factor is $\alpha_c(\mathrm{q}, T_e) = 2/[I\chi^0(\mathrm{q}, T_e)]$. The nonmagnetic state is linearly unstable to the planar spiral for $\alpha > \alpha_c$, assuming $I > 0$ and $\chi^0 > 0$. A value of $\alpha_c$ close to unity indicates sensitivity to a small field reduction. This expression assumes fixed nonmagnetic bands and a scalar interaction. In self-consistent calculations the corresponding test follows the moment as $\alpha$ varies; loss of the magnetic solution need not coincide with the linear instability when collapse is discontinuous.

For initial screening, we propose calculating moments in the ferromagnet and at selected finite wavevectors with the original potential and a reduced field (for example, $\alpha = 0.8$). If the moment is strongly reduced or sensitive to the functional, the calculation should be repeated with different initial moments. Additional wavevectors, a further field reduction, and temperature scans can then be used where needed. For configurations with distinct self-consistent solutions, the inverse susceptibility and constrained free energy should be calculated. The initial screening requires neither a many-body self-energy nor an equilibrium ordering temperature.

A field reduction that improves the exchange splitting in Ni need not improve the electronic structure of other metals or compounds. Where experimental spectra or more reliable electronic structure calculations are available, $\alpha$ can be calibrated independently. Otherwise a common set of scaling factors tests the sensitivity to the exchange field. The absence of a moment in one spiral does not rule out moment formation in another, including the preferred magnetic configuration. Magnetic ordering energies and structural stability must be assessed separately.

## VIII. Conclusions

At fixed moment directions and equal moment magnitudes, the linear Stoner criterion is determined by the inverse susceptibility of the nonmagnetic state averaged over the Fourier spectrum of the moment directions. Configurations with the same net magnetization can consequently have different Stoner temperatures.

The original LDA tight-binding Hamiltonians give ferromagnetic Stoner temperatures of approximately 5040, 5960, and 2920 K for Fe, Co, and Ni, respectively. At moderate spiral wavevectors the Fe and Co moments change relatively little, and their Stoner temperatures remain large. Ni is more sensitive to relative rotations of the moments. With the 3BS-derived bands, the ferromagnetic Stoner temperature of Ni decreases to 924 K while its reference spin moment decreases by only 16%. In a conical spiral with $q = 0.594\ \text{Å}^{-1}$ and a physical cone angle of $30°$, the moment at 174 K is $0.38\mu_B$, but the Stoner temperature is already below the experimental $T_C$.

The self-consistent LDA and GGA calculations confirm the configurational dependence of moment formation, but the magnitude of the effect depends strongly on the functional. In Fe the large moment at $H$ is suppressed by a reduction of the exchange field while the ferromagnetic moment remains substantial. GGA retains a moment at $H$ for $\alpha = 0.8$, unlike LDA. In Co the difference between the two functionals is particularly large for the $L$ and $K$ configurations of the fcc structure and for the antiparallel sublattice configuration of the hcp structure. In both functionals reducing the field can suppress moments at finite wavevectors even though the ferromagnetic moment survives. In unscaled Ni the electronic collapse scale at $L$ is much lower than the uniform one in both LDA and GGA. Reducing the field to bring the splitting at $L$ close to experiment lowers the uniform collapse scale to about 880 and 1100 K, respectively, and strongly suppresses the moment at one-third of $\Gamma X$ at the Curie-temperature scale.

In several GGA calculations, distinct self-consistent moments are obtained at the same wavevector from different initial polarizations. For unscaled fcc Co at $L$ and $K$ and Ni at $X$, the reported larger-moment solutions have lower electronic free energies. A single self-consistent calculation starting with a small moment can therefore give an incomplete picture of moment formation. The relative stability of the solutions at reduced exchange fields, the order of collapse, and the linear nonmagnetic instabilities require constrained free-energy and susceptibility calculations.

Both the tight-binding linear Stoner temperatures and the VASP collapse temperatures depend on magnetic configuration and electronic structure. Their comparison does not establish numerical equivalence of the two temperatures. The experimental $T_C$ is used only as a reference.

A magnetic model must reproduce the wavevector-dependent inverse susceptibility near the nonmagnetic state and the constrained free energy at finite moments. The fixed-magnitude approximation must be justified for the relevant magnetic configurations and temperatures.

For high-throughput searches, the moments at selected finite wavevectors with the original and reduced exchange-correlation fields, together with tests of different initial polarizations and electronic temperatures, can identify configurations in which moment formation is sensitive to the electronic approximation. Field scaling is a sensitivity test, not a universal correction to the exchange splitting.

## Acknowledgments

The work at Xiamen University was supported by the National Natural Science Foundation of China (Grant No. T2422016). The work of V.A. was supported by the DOE Established Program to Stimulate Competitive Research (EPSCoR) Grant No. DE-SC0024284. Ames National Laboratory is operated for the U.S. Department of Energy by Iowa State University under Contract No. DE-AC02-07CH11358.

**Supplementary Materials**

# Strong configurational dependence of the Stoner temperature in 3d metals

Shiya Chen[1], Yang Sun[1*], and Vladimir Antropov[2, 3†]

[1] Department of Physics, Xiamen University, Xiamen 361005, China

[2] Department of Physics and Astronomy, Iowa State University, Ames, IA 50011, USA

[3] Ames National Laboratory, Ames, Iowa 50011, USA

This pdf contains

Supplementary Tables S1–S5

[*]Email: yangsun@xmu.edu.cn

[†]Email: antropov@ameslab.gov

Table S1. Convergence of the extrapolated electronic collapse temperatures $T_{\mathrm{col}}(\mathrm{K})$ for selected Fe, Co, and Ni configurations. The original calculations use a target k-point spacing of $2\pi \times 0.025\text{Å}^{-1}$ and a plane-wave cutoff of 400 eV. The remaining columns show results obtained with a denser k-point mesh at 400 eV and with a 500 eV cutoff on the original mesh, respectively. The temperatures are obtained by linear extrapolation of $m^2$, following the procedure illustrated in Fig. 10. For Fe and Co, the ranges indicate the sensitivity to the selected fitting points. For Ni, the last three clearly magnetic points are used. The Ni results were obtained from collinear calculations, while the Fe and Co results were obtained from noncollinear spin-spiral calculations.

| XC | System | $q$ point | $\alpha$ | Original | $2\pi \times 0.018\ \text{Å}^{-1}$ | 500 eV |
| --- | --- | --- | --- | --- | --- | --- |
| LDA | bcc Fe | $\Gamma$ | 0.6 | 2131–2132 | 2128–2131 | 2130–2132 |
| LDA | fcc Co | $\frac{1}{2}\Gamma X$ | 0.8 | 1012–1102 | 1013–1120 | 1012–1098 |
| LDA | fcc Ni | $\Gamma$ | 1.0 | 2514 | 2526 | 2525 |
| GGA | bcc Fe | H | 0.8 | 1265–1320 | 1247–1299 | 1238–1288 |
| GGA | fcc Co | $\frac{1}{2}\Gamma X$ | 0.8 | 1870–1900 | 1870–1902 | 1871–1900 |
| GGA | fcc Ni | $\Gamma$ | 1.0 | 3027 | 3026 | 3009 |

Table S2. Dependence of the local spin moment ($\mu_B$/atom) on the initial moment, for selected configurations at an electronic temperature of 300 K. The initial moments are 0.1 and $2.0\mu_B$. For $\alpha = 1$, $\Delta F = F_{0.1} - F_{2.0}$ is the electronic free-energy difference in meV/atom between the two solutions; positive values favor the solution obtained from the larger initial moment. A dash denotes an unavailable energy comparison.

| | | | LDA moment | | GGA moment | | $\Delta F$ (meV/atom) | |
|---|---|---|---|---|---|---|---|---|
| System | $q$ point | $\alpha$ | 0.1 | 2.0 | 0.1 | 2.0 | LDA | GGA |
| fcc Co | $L$ | 1.0 | 0.025 | 0.025 | 0.051 | 1.100 | $\simeq 0$ | 11.6 |
| fcc Co | $K$ | 1.0 | 0.065 | 0.105 | 0.020 | 0.934 | $\simeq 0$ | 10.3 |
| bcc Fe | $H$ | 0.8 | 0.020 | 0.020 | 0.024 | 0.848 | – | – |
| fcc Ni | $X$ | 1.0 | 0.023 | 0.023 | 0.004 | 0.165 | $\simeq 0$ | 0.5 |
| hcp Co | $\Gamma$ | 0.6 | 0.029 | 0.028 | 0.089 | 0.495 | – | – |

For several configurations the GGA moment depends strongly on the initial spin polarization (Table S2). This occurs in fcc Co at $L$ and $K$ and in Ni at $X$ with the original potential, and in Fe at $H$ and hcp Co at $\Gamma$ with a reduced exchange field. The corresponding LDA calculations give much smaller changes between the two initializations. At the tested GGA points the path curves in Fig. 11 use the larger-moment solution. The small LDA moments from the separate initialization tests differ slightly from those in the path scans at $K$ in Co and $H$ in Fe. In unscaled GGA the larger-moment Co solutions have electronic free energies lower by 11.6 and 10.3 meV/atom at $L$ and $K$, respectively. For Ni at $X$ the reported difference is only 0.5 meV/atom, for which energy convergence is particularly important. These are comparisons within each fixed configuration, not comparisons with the ferromagnetic free energy. For the scaled Fe and hcp Co cases the relative energy and the longitudinal stability of the solutions have not been determined.

If both self-consistent solutions are locally stable, a nonmagnetic or weakly magnetic state can coexist with a finite-moment minimum (Sec. II). For example, a negative fourth-order coefficient and a positive sixth-order coefficient in the magnetic free energy permit this behavior [Eq. (18)]. Convergence to different moments alone does not establish the existence of two minima or the sign of the fourth-order coefficient. Nor does convergence from the larger initial moment establish global stability. Constrained calculations of $F(m, \mathbf{q}, T_e)$ and its derivatives, together with the nonmagnetic susceptibility, are needed to establish the order of collapse and locate the separate stability boundaries.

Table S3. Approximate electronic collapse scales $T_{\mathrm{col}}$ (K) of the substantial magnetic solutions in the VASP spiral scans. Entries with $>3000$ denote substantial moments persisting to the highest calculated temperature, not a bound on the linear $T_S$; a dash denotes only small or vanishing moments throughout the scan (typically below $0.03\mu_B$). Ranges describe the variation of the extrapolation of $m^2$ with the fit window (last two to all selected points), rounded outwards; they are neither statistical error bars nor established linear Stoner roots. The fit windows are given in Table S4. The collinear Ni calculations in Fig. 10 are separate from the spiral $\Gamma$ runs.

| | | $\alpha = 1$ | | $\alpha = 0.8$ | | $\alpha = 0.6$ | |
| --- | --- | --- | --- | --- | --- | --- | --- |
| Metal | Config. | LDA | GGA | LDA | GGA | LDA | GGA |
| Fe | $\Gamma$ | $>3000$ | $>3000$ | $>3000$ | $>3000$ | $\sim 2130$ | $\sim 2870$ |
| Fe | $H$ | $>3000$ | $>3000$ | – | 1260–1330 | – | – |
| Co (fcc) | $\Gamma$ | $>3000$ | $>3000$ | 2100–2150 | $>3000$ | – | – |
| Co (fcc) | $\frac{1}{2}\Gamma X$ | $>3000$ | $>3000$ | 1000–1110 | 1860–1910 | – | – |
| Co (fcc) | $W$ | 1500–1650 | $>3000$ | – | – | – | – |
| Ni | $\Gamma$ | $\sim 2550$ | $>3000$ | $\sim 1660$ | 1980–2000 | 910–920 | 1110–1120 |
| Ni | $\frac{1}{3}\Gamma X$ | 1650–1680 | 2110–2150 | 820–840 | 1140–1180 | – | 320–370 |
| Ni | $L$ | 630–650 | 920–950 | – | 370–380 | – | – |

Table S4. Temperature windows (K) used for the extrapolations of $m^2$ in Table S3. All calculated points in each stated interval enter the largest fit window. For Ni at $\frac{1}{3}\Gamma X$, $\alpha = 0.6$, and at $L$, $\alpha = 0.8$, the low-temperature GGA moments are small and the estimates are particularly sensitive to residual moments. A dash denotes no extrapolation.

| Metal | $q$ point | $\alpha$ | LDA | GGA |
| --- | --- | --- | --- | --- |
| Fe | $\Gamma$ | 0.6 | 1600–2100 | 2500–2800 |
| Fe | $H$ | 0.8 | – | 600–1200 |
| Co | $\Gamma$ | 0.8 | 1600–2100 | – |
| Co | $\frac{1}{2}\Gamma X$ | 0.8 | 600–1000 | 1600–1840 |
| Co | $W$ | 1 | 1200–1500 | – |
| Ni | $\Gamma$ | 1 | 2000–2500 | – |
| Ni | $\Gamma$ | 0.8 | 1200–1600 | 1700–1950 |
| Ni | $\Gamma$ | 0.6 | 600–900 | 900–1080 |
| Ni | $\frac{1}{3}\Gamma X$ | 1 | 900–1600 | 1600–2100 |
| Ni | $\frac{1}{3}\Gamma X$ | 0.8 | 600–800 | 900–1140 |
| Ni | $\frac{1}{3}\Gamma X$ | 0.6 | – | 140–300 |
| Ni | $L$ | 1 | 400–600 | 660–900 |
| Ni | $L$ | 0.8 | – | 180–300 |

The moments at selected wavevectors are plotted as functions of electronic temperature in Fig. 12. The temperature scans were not systematically repeated using both initial-moment choices listed in Table S2. After the rapid decrease of the substantial-moment solution, a small residual moment often persists. We estimate the collapse scale by linearly extrapolating $(m^2)$ to zero using the preceding part of each curve (Tables S3 and S4). The estimates are sensitive to the fitting interval, particularly when the moments are small or $(m^2)$ varies nonlinearly with temperature. These extrapolations do not determine the order of the transition or the free-energy crossing between distinct self-consistent branches.

**Table S5.** Local spin moments (μB/Ni) and electronic free-energy differences for collinear ferromagnetic and noncollinear ($\Gamma$)-point calculations of ferromagnetic Ni at 3000 K. The initial moments are 0.1 and 2.0 $\mu_B$/Ni. The free-energy difference is defined as $\Delta F = F_{0.1} - F_{2.0}$ for each calculation method and k-point mesh.

| Calculation | k mesh | Initial moment | Final moment | ΔF (meV/Ni) |
| --- | --- | --- | --- | --- |
| Collinear | $20^3$ | 0.1 | 0.067 | -0.0005 |
| Collinear | $20^3$ | 2.0 | 0.072 | — |
| Collinear | $32^3$ | 0.1 | 0.067 | -0.0005 |
| Collinear | $32^3$ | 2.0 | 0.071 | — |
| Noncollinear | $20^3$ | 0.1 | 0.083 | 0.0058 |
| Noncollinear | $20^3$ | 2.0 | 0.126 | — |
| Noncollinear | $32^3$ | 0.1 | 0.086 | 0.0047 |
| Noncollinear | $32^3$ | 2.0 | 0.125 | — |